# Topology-Induced Equilibrium-SAT-Based Post-Quantum Cryptography

Keum-Bae Cho[1,2,*]

**Affiliations:**

[1]Department of Electrical Engineering and Computer Science, Seoul National University, Seoul, Republic of Korea. [2]Pegasus Robotics, Seoul, Republic of Korea.
*Corresponding author: kbcho98@snu.ac.kr

# Abstract

Current post-quantum public-key cryptography (PQC) employs approaches that establish computational asymmetry between public and private keys by using noise or errors to make recovery difficult, or by concealing algebraic or combinatorial structures required for decryption within public representations. Although these approaches have demonstrated high practical utility and have progressed toward international standardization, noise- and error-based schemes require careful parameter selection and the associated implementation overhead, while structure-hiding approaches may leave residual structural information in public representations that can provide clues for recovery attacks.

Designing new post-quantum cryptography requires computationally hard problems that can serve as a mathematical foundation for cryptographic security. Although many NP-hard problems have been studied, worst-case hardness alone does not guarantee that cryptographically hard instances are consistently generated during public-key generation. Therefore, directly applying NP-hard problems to public-key cryptography requires a mechanism for systematically generating hard instances.

In this work, we propose a new topology as a Hardness Filter that structurally restricts the generation of easy instances by combining structures from two representative NP-complete problems, SAT and Hamiltonian Cycle (HC). This topology is constructed using a Toroidal Binomial Lattice (TBL) and Modular Stride Encapsulation (MSE). By restricting the generation distribution so that public-key instances share the same Topology Invariant that determines hardness, the proposed method provides a public-key generation mechanism that consistently generates hard instances.

We further combine the Equilibrium-SAT-based cryptosystem made publicly available on arXiv in 2025[1] with this topology-based public-key generation method to propose a new post-quantum cryptosystem that does not rely on noise, termed Topology-Induced Equilibrium-SAT-Based Post-Quantum Cryptography.

The proposed algorithm establishes computational asymmetry between public and private keys and computational asymmetry between plaintexts and ciphertexts through different mathematical structures. It also structurally controls the hardness of the public-key generation distribution by using topology instead of noise, and no decryption failure occurs for correctly generated keys and ciphertexts. Furthermore, the proposed structure can be extended to cooperative decryption, hierarchical encryption, and homomorphic encryption.

# Introduction

Worst-case hardness of a computational problem does not imply that every instance of the problem is difficult. Rather, it means that computationally hard instances exist and, assuming $P \neq NP$, that no polynomial-time algorithm can solve all instances of the problem.

In contrast, average-case hardness does not merely mean that hard instances exist. It means that no polynomial-time algorithm can solve, with high success probability, instances drawn from a specified generation distribution.[2]

Average-case hardness therefore depends not only on the properties of the problem itself, but also on how instances are generated and what distribution those instances form.

This distinction is particularly important in public-key cryptography. An attacker does not face the hardest instances existing within a problem class, but rather the instances actually produced by the public-key generation algorithm.

Therefore, using an NP-hard problem in public-key cryptography requires a key-generation method that structurally constrains the generation distribution so that the resulting public-key instances exhibit average-case hardness. Even assuming $P \neq NP$, the worst-case hardness of an NP-hard problem alone does not guarantee that a public-key generation algorithm excludes easy instances and consistently generates cryptographically hard ones, limiting its direct application to public-key cryptography.[2]

Such average-case hardness is an important condition underlying the computational asymmetry required in public-key cryptography. Generating a public key from a private key should be efficient, whereas recovering the private key from the public key should be computationally difficult. Public-key cryptography, however, requires another form of computational asymmetry. Generating a ciphertext from a plaintext should be efficient, whereas recovering or distinguishing the plaintext from the ciphertext without the private key should be computationally difficult.

Multivariate- and isogeny-based cryptography establishes such computational asymmetry by hiding secret information within algebraic structures, but the underlying algebraic structure itself consequently becomes a target of analysis.[3,4]

In contrast, lattice- and code-based cryptography uses errors or noise as important elements for establishing computational asymmetry. In lattice-based cryptography in particular, theoretical foundations have been established that connect the hardness of worst-case problems to that of average-case problems through appropriate probability distributions.[5–8]

Building on these theoretical advances, lattice-based cryptography, represented by ML-KEM standardized by the U.S. National Institute of Standards and Technology (NIST), has become a central technology in modern PQC. The code-based cryptosystem HQC has also been selected by NIST for future standardization, further establishing computational asymmetry based on errors or noise as an important design principle in PQC.[9,10]

However, these reductions rely on quantitative connections between worst-case SVP/SIVP-family problems with polynomial approximation factors and average-case problems, and the precise approximation hardness and approximation gaps continue to be investigated.[6–8] Moreover, approaches based on errors or noise may require careful parameter settings and complex auxiliary operations, and some constructions inherently involve a nonzero possibility of decryption failure.[9]

This leads us to a fundamental question.

Can the average-case hardness and computational asymmetry required for public-key cryptography be achieved without relying on noise?

Motivated by this question, Equilibrium-SAT-Based Post-Quantum Cryptography was recently proposed, using random sampling without noise.[1]

Equilibrium-SAT-based cryptography is based on SAT, a canonical NP-complete problem. It defines a new class of SAT problems with stronger conditions for a solution than conventional SAT and constructs a noise-free public-key cryptosystem in which the CNF constituting the SAT problem serves as the public key and a solution to the CNF serves as the private key.[1]

However, the previous Equilibrium-SAT-based cryptosystem did not provide a structural guarantee that the instances generated as public keys consistently maintain sufficient cryptographic hardness.

This leads us to a second question.

Can we construct a Hardness Filter that structurally restricts the generation of easy instances of an NP-hard problem and produces a public-key generation distribution with consistent hardness characteristics?

In this work, we address this problem by combining the structural properties of two canonical NP-complete problems, SAT and Hamiltonian Cycle (HC).

# Results

## Equilibrium-SAT Cryptographic Framework

Before describing the specific public-key generation method, we first briefly introduce the core idea of the Equilibrium-SAT-based public-key cryptosystem proposed in previous work.

The conventional SAT problem asks whether truth values can be assigned to variables such that every clause contains at least one TRUE literal.

Previous work strengthened the satisfiability condition of SAT by extending it to the problem of assigning truth values to variables such that the numbers of TRUE and FALSE literals in each clause are balanced, and defined this problem as Equilibrium-SAT (E-SAT).

Formally, Equilibrium k-SAT is defined as the problem in which each k-CNF clause contains exactly $\lfloor k/2 \rfloor$ or $\lceil k/2 \rceil$ TRUE literals. In particular, for $k = 3$, each clause must contain exactly one or two TRUE literals, and thus the clause-level satisfiability condition coincides with that of Not-All-Equal 3-SAT (NAE-3SAT).[1,11]

In the previous work, Equilibrium-4SAT was used to generate public keys for illustrating the concept. First, an equilibrium solution to be used as the private key was randomly generated, and Equilibrium-SAT clauses having this equilibrium solution as a solution were constructed and used as the public key.

During encryption, a predetermined number of CNF clauses are randomly selected from the public key, and a literal count spectrum vector is generated by counting the occurrences of each literal in the selected clauses.

When the plaintext is 1, this vector is used without modification. When the plaintext is 0, the counts of one literal and its complementary literal are exchanged to generate the ciphertext.

During decryption, the inner product between the private key and the literal count spectrum vector is computed, and the resulting inner-product value is defined as the satisfiability measure.

Because the number of clauses used for encryption and the number of TRUE literals in each clause are fixed, a constant satisfiability measure value is always obtained through the inner-product computation when the plaintext is 1. In contrast, when the plaintext is 0, exchanging the counts of a literal and its complementary literal produces a different value, allowing the original plaintext to be recovered.

The previous work further extended this concept by proposing a method for simultaneously encrypting multiple bits in a single ciphertext and a method for improving efficiency by dividing the public key into two groups when each clause contains an odd number of literals.[1]

For the parameters presented in the previous work, comparison with ML-KEM shows that the public key and ciphertext are tens of times larger, whereas the private key is several to tens of times smaller. Because no noise is used, the scheme also has the advantage of a zero decryption failure probability.[1,9]

The encryption and decryption processes are also simple; in particular, decryption requires only a single inner-product computation.

However, the previous scheme did not provide a systematic public-key generation method for producing Equilibrium-SAT instances with sufficient cryptographic hardness.

In this work, we embed the topological structure of HC into SAT and construct all public-key instances to maintain the same Topology Invariant that determines hardness. We thereby propose a public-key generation structure, termed the Topology-Induced Hardness Filter, for structurally controlling the hardness of the public-key generation distribution.

## Topology-Induced Hardness Filter

The Topology-Induced Hardness Filter consists of a Toroidal Binomial Lattice (TBL) and Modular Stride Encapsulation (MSE). TBL forms a global cyclic topology in Equilibrium-SAT, while MSE forces this cyclic topology to be reflected in the search for Equilibrium-SAT solutions.

The computational structure of TBL-MSE can be interpreted from two complementary perspectives. From a graph-theoretic perspective, solution search is linked to the identification of a global cyclic structure. From a Violation–Repair perspective, a flip of a literal value required to repair a violation of the equilibrium condition propagates along connections between complementary literals. We describe the roles of TBL and MSE from these two perspectives below.

### *Toroidal Binomial Lattice (TBL)*

TBL originates from the connectivity concept of resolution paths used in proofs of SAT unsatisfiability.[12] The connectivity structure is extended so that the TRUE or FALSE information hidden in an individual literal cannot be easily traced from local connections alone, and these connections are cyclically coupled to form a toroidal structure. We define this structure as the Toroidal Binomial Lattice (TBL).

Each node in a TBL consists of two 2-CNF clauses that share one literal. We define this shared literal as the Dominant Literal. The remaining position in each 2-CNF clause contains a complementary literal corresponding to the Dominant Literal of another node, such that Dominant Literals and their complementary literals are interconnected throughout the torus (Fig. 1(a)–(c)).

In the graphical representation, the two 2-CNF clauses sharing a Dominant Literal are represented as a single node. The shared Dominant Literal is placed in the front circle, while the remaining literals in the two clauses are placed in the two circles behind it. When literals are subsequently added through MSE to construct 3-CNF clauses, an additional circle is placed above each of the two rear circles, and the newly added literals are inserted into these circles (Fig. 1(d)–(e)).

First, a reference Equilibrium solution $\sigma$ is selected, and the literals contained in $\sigma$ are chosen as Dominant Literals. By constructing each 2-CNF clause using a Dominant Literal and a complementary literal connected to it, each clause contains one TRUE literal and one FALSE literal under $\sigma$, thereby satisfying the Equilibrium condition. The global complementary solution $\neg\sigma$, obtained by simultaneously reversing all truth values, also satisfies the same Equilibrium condition. Therefore, $\sigma$ and $\neg\sigma$ form the two complementary reference Equilibrium solutions of the TBL.

By mapping each TBL node to a vertex and each connection between a Dominant Literal and its complementary literal to an edge, the TBL can be represented as a 4-regular graph in which each vertex has bounded in-degree and out-degree.

After extracting the clauses from the TBL, randomly shuffling the literal order within each clause and the overall clause order, and revealing the connection information corresponding to the nodes, the problem of reconstructing the global cyclic loop that constitutes the original TBL is connected to an HC-type cycle-search problem.[13]

However, since Equilibrium-SAT at this stage is constructed as a 2-CNF formula, finding a solution to the CNF belongs to a tractable class of problems. Therefore, Modular Stride Encapsulation (MSE) is applied so that the difficulty of finding a global cyclic loop in the TBL is inherited by the difficulty of finding an Equilibrium-SAT solution.

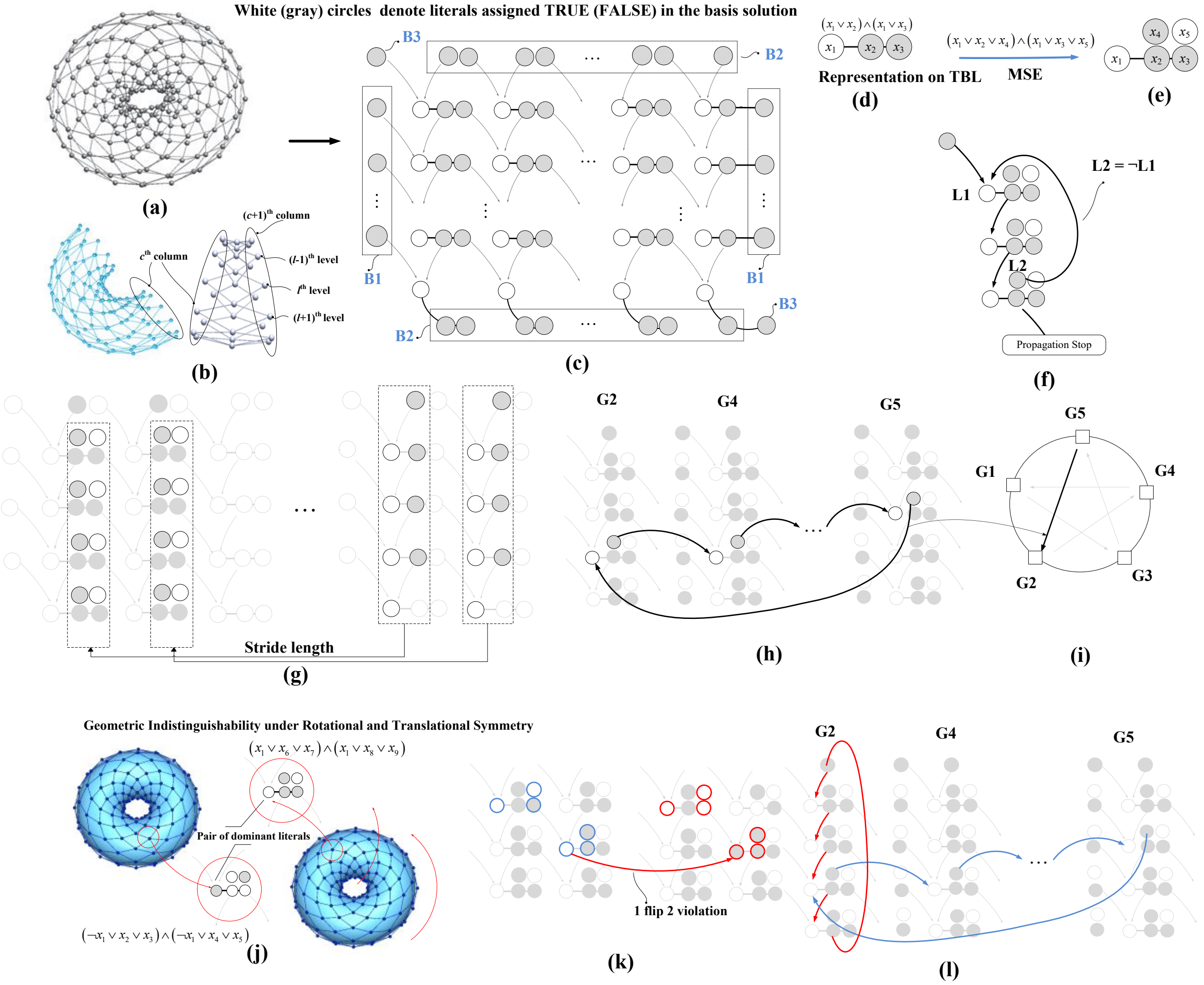

Figure 1. Topology-based ESAT generation framework using the Toroidal Binomial Lattice (TBL) and Modular Stride Encapsulation (MSE). (a) Geometric structure of the Toroidal Binomial Lattice (TBL). (b) Level and column structure of the TBL. (c) TBL structure unfolded onto a plane under periodic boundary conditions. (d) Graph representation of a TBL node in which two 2-CNF clauses share a single Dominant Literal. (e) Graph representation of two 3-CNF clauses obtained by adding auxiliary literals through MSE. (f) Example in which a short cyclic loop is formed through local

connections. (g) Example of MSE in which auxiliary literals are selected and connected from columns separated by a prescribed stride. (h)–(i) Example showing how the modular stride orbit traverses all columns according to the gcd condition between the number of columns and the stride. (j) Dual-TBL-MSE structure formed by combining two complementary TBLs. (k) Example showing that a single Dominant Literal flip produces two equilibrium violations in the two clauses sharing that literal. (l) Example of global non-contractible cyclic loops formed in the horizontal and vertical directions of the TBL.

### *Modular Stride Encapsulation (MSE)*

MSE extends the existing 2-CNF clauses to 3-CNF clauses by adding auxiliary literals. For the two clauses constituting each node, auxiliary literals are selected from columns separated by a predetermined stride. One is randomly selected from the Dominant Literal group and added to one clause, while another is randomly selected from the complementary Dominant Literal group and added to the other clause (Fig. 1(g)).

This asymmetric addition of literals couples the process of searching for a global cyclic loop in the TBL with the process of finding an Equilibrium solution to E-3SAT. Furthermore, selecting auxiliary literals from columns separated by the stride restricts equilibrium consistency from closing through local connections alone and causes the global cyclic structure to be reflected in the solution search.

From the perspective of finding an equilibrium solution of the CNF, if one Dominant Literal is flipped from the reference equilibrium assignment, the equilibrium condition of a clause containing that literal is violated. Repairing this violation requires a flip of another connected literal, and this flip generates a new violation of the equilibrium condition in an adjacent clause through the connections between Dominant Literals and their complementary literals. Consequently, a single local flip induces a chain of repair propagation along the connected clauses.

MSE also plays an important role from the Violation–Repair perspective. The column from which an auxiliary literal is selected determines whether repair propagation initiated by a single violation of the equilibrium condition can terminate in a short local cycle or must propagate along a longer cyclic structure traversing the torus (Fig. 1(f)).

For this purpose, MSE selects auxiliary literals from columns separated by a predetermined stride $s$. In particular, by imposing a condition such as $\gcd(s, C) = 1$ between the number of columns $C$ in the torus and the stride $s$, the stride orbit over the column indices can be prevented from being confined to a short cycle involving only a subset of the columns and can instead be constructed to traverse all columns (Fig. 1(h)–(i)).

### *Dual-TBL*

The literals in the E-3SAT clauses generated through MSE form a multiset that allows repeated occurrences. Although an Equilibrium-SAT instance can be constructed using a single TBL-MSE, this study employs a Dual-TBL-MSE structure to increase the multiplicity of the literals in the multiset and to distribute the connections between literals and their complementary literals across a more complex topology.

A Dual-TBL is constructed by combining two TBLs that have a complementary relationship (Fig. 1(j)). Consequently, the occurrences and connectivity of a literal and its complementary literal corresponding to the same variable are distributed across the two TBLs. This increases their multiplicity in the multiset while coupling the local literal relationships formed within each TBL to consistency conditions between the two topologies.

Another important role of the Dual-TBL is to suppress additional equilibrium solutions. In a Single-TBL-MSE, only the constraints within a single TBL need to be satisfied, whereas in a Dual-TBL-MSE, a candidate solution must simultaneously satisfy the complementary consistency conditions imposed by both TBLs. Consequently, some candidate solutions satisfying the constraints of one TBL are eliminated by the constraints of the other, reducing the probability that additional Equilibrium solutions are generated.

Thus, Dual-TBL-MSE serves three roles: (i) increasing multiset multiplicity, (ii) increasing the complexity of the connectivity between literals and their complementary literals, and (iii) suppressing additional Equilibrium solutions.

Unless otherwise stated, the analyses and experimental evaluations of the solution space and hardness properties of public-key instances presented below are based on the Dual-TBL-MSE structure.

The procedure for generating E-3SAT instances using the TBL-MSE structure is described in detail in Supplementary Note 1. In addition, Supplementary Note 2 presents the solution-recovery correspondence showing that the cyclic structure of the TBL prior to the application of MSE (pre-MSE TBL) can be reconstructed from an E-3SAT Equilibrium solution, and that the corresponding TBL-HC4 cyclic path can then be traced in polynomial time.

# Core Structural Properties of TBL–MSE

The combination of TBL and MSE integrates graph-based cyclic search and Violation–Repair propagation in Equilibrium-SAT into a unified solution-search structure. From a graph-theoretic perspective, solution search is linked to the identification of a hidden global cyclic structure, whereas from a Violation–Repair perspective, repair of a local violation of the equilibrium condition propagates globally along connected paths.

The TBL–MSE structure has two core structural properties.

First, MSE restricts local repair propagation from closing through short local cycles and couples it to a global consistency structure determined by non-contractible cycles of the torus. For a square toroidal construction with $n = \ell^2$, the shortest non-contractible cycle has length $\ell$ (Fig. 1(l)). We denote this minimum non-contractible cycle length by $L$ and define it as the Topology Invariant of TBL–MSE. Thus, as the system size increases, the structural range of global consistency required to repair a local violation of the equilibrium condition also increases.

Second, because the two clauses of each TBL node share a single Dominant Literal, the possible repair choices in the Violation–Repair process form a binomial branching hierarchy. Consequently, multiple global repair trajectories arise from choices that appear identical or similar at a local scale, forming a structural candidate space whose elements must be distinguished from the correct global cyclic structure.

Thus, TBL provides the global cyclic topology underlying solution search, while MSE couples this cyclic structure to Equilibrium-3SAT solution search and Violation–Repair propagation. These structural properties, together with the complementary consistency conditions of the Dual-TBL, suppress additional equilibrium solutions while forming a structural candidate space for identifying the correct global solution, thereby providing the structural basis for the hardness analyzed below.

# Analysis of Hardness

Equilibrium-SAT imposes stronger constraints than conventional SAT because each clause must satisfy a prescribed Equilibrium condition. Before analyzing the number of solutions that may exist in addition to the planted equilibrium solution, we first consider the number of solutions that remain when the Equilibrium condition is relaxed to the satisfiability condition of conventional SAT. Here, an assignment that satisfies the conventional SAT condition without imposing the Equilibrium condition is defined as a relaxed solution.

The reason for considering relaxed solutions is that the two conditions respond differently to a flip of a Dominant Literal. When a single Dominant Literal is flipped from the planted assignment, the two clauses sharing that Dominant Literal violate the Equilibrium condition (Fig. 1(k)). In contrast, when the condition is relaxed to conventional SAT satisfiability, a T-T-T clause is allowed and only an F-F-F clause violates the satisfiability condition. Therefore, a violation occurs in only one of the two clauses.

The relaxed solution space is therefore a broader space that contains the exact equilibrium solution space and provides an upper candidate space for evaluating the number of SAT-satisfying candidate assignments that may exist around the planted solution. Supplementary Note 3 first analyzes the probability of generating such relaxed solutions in Single-TBL–MSE and then examines how much Dual-TBL–MSE reduces this candidate space. It then applies the stronger Equilibrium condition to analyze how the probability of generating additional equilibrium solutions other than the planted equilibrium solution and its complement changes with system size.

From this solution-space analysis and the structural properties of TBL–MSE described above, the following two main results are derived.

## *Theorem 1. Exponential Suppression of Alternative Solutions*

For instances generated by Dual–TBL–MSE, under a uniform sampling model in which each Dominant Literal is independently randomly flipped relative to the planted equilibrium solution, the probability of generating an additional equilibrium solution decreases exponentially as the system size increases.

## *Theorem 2. Topology-Induced Exponential Growth of the Global Search Space*

The structural candidate search space formed by Dual–TBL–MSE grows exponentially with the Topology Invariant L.

The precise conditions and detailed proofs of Theorem 1 and Theorem 2 are provided in Supplementary Note 3 and Supplementary Note 4, respectively.

# Experimental Verification

The theoretical analysis presented in the preceding section leads to two clear experimental predictions.

First, according to Theorem 1, the probability of generating additional equilibrium solutions in the Dual–TBL–MSE structure decreases rapidly as the system size increases.

Second, even when the solution space is strongly constrained, the topological search barrier analyzed in Theorem 2 increases the structural candidate search space, and the actual search difficulty is therefore predicted to increase rapidly with system size.

We now examine whether the experimental results are consistent with these theoretical predictions.

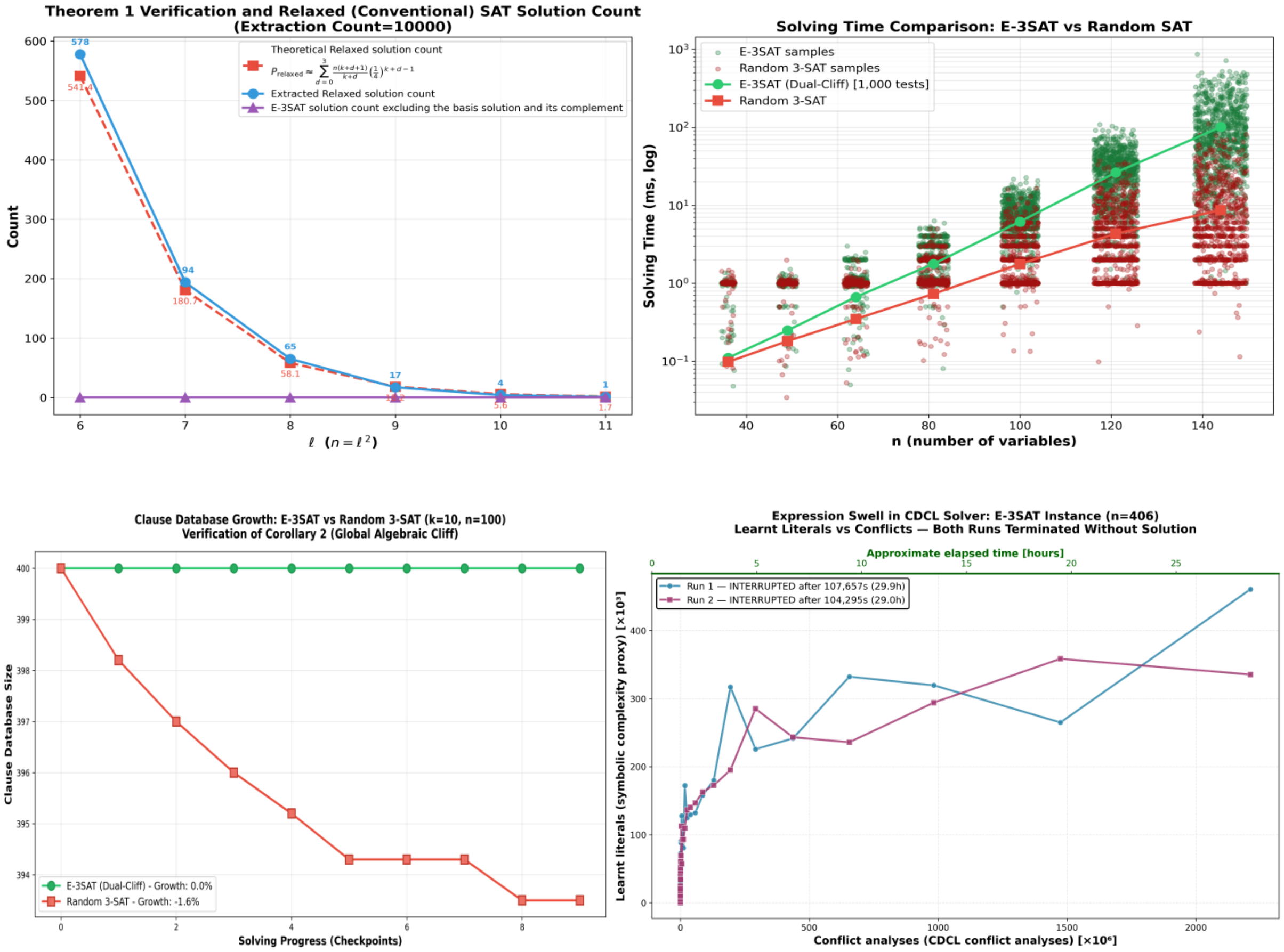

Figure 2. Experimental verification of Theorems 1 and 2 in E-3SAT. (Top left) Changes in the theoretical and experimentally observed numbers of relaxed solutions and additional equilibrium solutions with problem size. (Top right) Comparison of the average solving times of E-3SAT and random 3-SAT. (Bottom left) Changes in clause database size during CDCL solving. (Bottom right) Changes in the cumulative number of learned literals with the number of conflict analyses.

## *Experimental Evidence of Theorem 1*

The first prediction concerns the number of solutions.

Supplementary Note 3 theoretically derives the probability of generating a relaxed solution when the Equilibrium condition is relaxed to the satisfiability condition of conventional SAT, yielding the following result.

$$\mathrm{P}_{relaxed} \approx \sum_{k=l}^{l+3} \frac{n(l+1)}{l} \left(P_{flip}\right)^{k-1}, \ P_{flip} = \frac{1}{4}$$

Figure 2 (upper left) shows the numbers of relaxed solutions observed over 10,000 trials for E-3SAT instances generated by the proposed structure, together with the number of additional equilibrium solutions other than the planted equilibrium solution and its complement. As the system size $\ell$, and thus $n = \ell^2$, increases, the observed number of relaxed solutions decreases rapidly, consistent with the theoretical prediction derived in Supplementary Note 3. In addition, no equilibrium solution other than the planted equilibrium solution and its complement was observed at any of the system sizes examined.

These results are consistent with the theoretical result of Theorem 1 that the probability of generating an additional equilibrium solution decreases exponentially as the system size increases.

## *Experimental Evidence of Theorem 2*

The second prediction concerns computational difficulty rather than the number of solutions.

According to the preceding analysis, strongly constraining the solution space does not necessarily make the search easy. Because a globally consistent path must be identified among many repair trajectories that appear locally similar, the search difficulty increases rapidly with system size.

Figure 2 (upper right) shows the computational behavior associated with this prediction.

Here, we compared the mean solving times of E-3SAT and Random 3-SAT generated at $\alpha = m/n = 4$, near the SAT–UNSAT phase-transition region.[16] The two instance sets were compared using the same numbers of variables $n$ and clauses $m$.

The mean solving time of Random 3-SAT increases relatively gradually with system size, whereas E-3SAT exhibits a much steeper increase even on a logarithmic scale.

These results show that the mean solving time of E-3SAT increases rapidly with system size, exhibiting computational behavior consistent with the topological search barrier analyzed in Theorem 2. In particular, the fact that this difference persists even when E-3SAT is compared with Random 3-SAT having the same $n$ and $m$ suggests that the observed increase in computational difficulty is associated with the structural constraints imposed by TBL–MSE rather than simply with differences in problem size.

### *Structural Dynamics During Search*

We next analyzed how this computational behavior manifests in the internal dynamics of the solver.

Figure 2 (lower left) shows how the size of the clause database changes during the operation of the CDCL solver.

For Random 3-SAT, the size of the clause database gradually decreases as clause learning and clause database management proceed. In contrast, for E-3SAT, the size of the clause database remains nearly unchanged throughout the search process.

This difference is consistent with the behavior that the topologically structured constraints of E-3SAT are not easily reduced through the local conflict analysis and clause database management processes of CDCL. In other words, these results support the interpretation that global cyclic constraints are difficult to simplify effectively through local conflict analysis alone.

### *Search Dynamics under Global Topological Constraints*

Figure 2 (lower right) shows how the number of learned literals changes during the conflict analysis process.

In two independent E-3SAT runs, the number of learned literals did not converge monotonically toward a single stable level. Instead, it increased as conflict analysis proceeded, decreased following clause database management by the solver, and then began to increase again, producing a repeatedly observed pattern. In both runs, the solver was terminated without finding a solution after more than $10^5$ conflict analyses over approximately 29–30 hours.

These repeated increases and decreases show that, even as the solver accumulates local conflict information through learning, it does not continuously compress this information into a small and stable representation. The observation of similar behavior in two independent E-3SAT runs of the same size shows that this phenomenon is reproducible across independent runs rather than being confined to a particular execution.

These solver-level dynamics do not by themselves directly verify the exponential growth of the candidate space established in Theorem 2. However, when considered together with the rapid increase in average solving time with system size, they support the interpretation that global topological constraints are not easily eliminated by local conflict learning alone and show that the topological search barrier analyzed in Theorem 2 is reflected in the actual search behavior of the solver.

# Generalization of the TBL–MSE Framework

## *Structural Generalization of TBL–MSE*

Thus far, we have described the basic TBL–MSE construction using a binomial branch in which two clauses share a single Dominant Literal and each clause contains three literals. However, the proposed topological structure is not limited to this specific construction.

More generally, we can consider a structure in which a single Dominant Literal is shared by $r$ clauses, with each clause consisting of $k$ literals. In this case, the Dominant Literal acts as a junction connecting the $r$ clauses, while MSE couples these local junctions into a global modular constraint structure by connecting additional literals selected from separated columns.

The current E-3SAT construction can therefore be regarded as one instance of this generalized structure. For example, by increasing the clause width, the same TBL–MSE principle can be extended to E-4SAT or, more generally, to E-$k$ SAT structures. Likewise, the current binomial branch, in which a single Dominant Literal connects two clauses, can conceptually be extended to a triple branch connecting three clauses or to a general $r$-way branch.

Conceptually, the current structure

$$\text{2-way branch} + \text{E-3SAT}$$

can be generalized to

$$r\text{-way branch} + \text{E-}k\text{SAT},$$

where $r$ denotes the number of clauses coupled to a single Dominant Literal and $k$ denotes the number of literals in each clause.

The core design principle remains the same under this generalization. Local Equilibrium constraints are coupled through Dominant Literals, and MSE connects these local couplings to a global cyclic structure, thereby structurally controlling the hardness of the public-key generation distribution.

To illustrate the generalization with respect to clause width, we present E-4SAT and E-5SAT constructions as concrete examples. For $k = 4$, to generate a 4-CNF satisfying the Equilibrium condition, one literal is randomly selected from the Dominant Literal set and one from its complementary literal set in two adjacent columns located a stride $s$ away, and these literals are added to the existing 2-CNF clauses of the TBL during the MSE process. For $k = 5$, three adjacent columns located a stride $s$ away from the current column are selected during the MSE process. From the Dominant Literal sets and their complementary literal sets in these three columns, a total of six additional literals are randomly selected: three literals that evaluate to TRUE and three literals that evaluate to FALSE under the reference equilibrium assignment. Among these additional literals, two TRUE literals and one FALSE literal (TTF) are added to one of the two original 2-CNF clauses of the TBL, while one TRUE literal and two FALSE literals (TFF) are added to the other 2-CNF clause. Accordingly, the original $TF$ equilibrium patterns of the two clauses are extended as

$$
\begin{aligned}
TF + TTF &\rightarrow TFTTF\ (3T2F), \\
TF + TFF &\rightarrow TFTFF\ (2T3F),
\end{aligned}
$$

respectively. Thus, the two clauses form E-5SAT equilibrium clauses in which one contains one more TRUE literal than FALSE literals, whereas the other contains one more FALSE literal than TRUE literals.

For larger $k$, the clause width can similarly be increased by increasing the number of columns participating in MSE. In contrast, extension to an $r$-way branch in which a single Dominant Literal connects three or more clauses, together with an analysis of its structural properties, is left for future work.

### *Multi-TBL Extension and Literal Multiplicity*

The number of TBLs used in the TBL–MSE framework can be determined by considering both the clause-to-variable ratio and literal multiplicity. A single basic TBL consists of $n$ variables and $2n$ clauses, giving a clause-to-variable ratio of

$$
\frac{m}{n} = 2.
$$

When MSE is applied to extend each clause to an E-$k$ SAT structure, the total number of literal occurrences in a single TBL becomes $2kn$. Therefore, with respect to the $2n$ complementary literal coordinates, the average literal multiplicity is

$$
\mu = \frac{2kn}{2n} = k.
$$

When $t$ TBLs sharing the same set of variables are combined, the total number of clauses becomes $2tn$, and thus

$$
\frac{m}{n} = 2t,
$$

while the average literal multiplicity becomes

$$
\mu = tk.
$$

Therefore, the number of TBLs $t$ and the clause width $k$ can be used as structural parameters for jointly controlling the clause density and literal multiplicity of the public key.

In this study, when selecting the number of TBLs, we also consider the satisfiability phase-transition regions reported in the literature for uniform random k-SAT as a design reference. For Random 3-SAT, the critical clause-to-variable ratio is known to be approximately 4.27, while for Random 4-SAT it is approximately 9.93.[16]

Accordingly, for E-3SAT, we use a Dual-TBL–MSE structure that combines two TBLs. When $t = 2$ and $k = 3$, the clause-to-variable ratio is 4 and the average literal multiplicity is $\mu = 6$, yielding a clause density close to the phase-transition ratio of Random 3-SAT.

For E-4SAT, we use a Multi-TBL–MSE structure that combines five TBLs. When $t = 5$ and $k = 4$, the clause-to-variable ratio is 10 and the average literal multiplicity is $\mu = 20$, yielding a clause density close to the phase-transition ratio of Random 4-SAT.

For E-5SAT, we use a Multi-TBL–MSE structure combining four TBLs as a representative configuration. When $t = 4$ and $k = 5$, the clause-to-variable ratio is 8 and the average literal multiplicity is $\mu = 20$. This configuration extends the clause width to 5 while maintaining the same average literal multiplicity as E-4SAT and is used as a representative configuration for analyzing the cryptographic parameters and performance of E-5SAT. Increasing the number of TBLs can produce a clause density closer to the satisfiability phase-transition ratio of Random 5-SAT; however, this also increases the literal multiplicity and public-key size. Therefore, considering the trade-off between clause density and public-key size, we use $t = 4$ as the representative parameter for E-5SAT.

Increasing the number of TBLs in this construction does more than simply increase the clause density. Because the same literals repeatedly participate in multiple TBLs and MSE connections, literal multiplicity increases and the connectivity between literals and their complementary literals becomes more complex. The Multi-TBL structure therefore provides a means of simultaneously increasing the connectivity complexity of the Topology Layer and the multiplicity observed in the Spectrum Layer.

Importantly, the random $k$-SAT phase-transition ratios described above[16] do not represent hardness thresholds for the TBL–MSE generation distribution considered in this work. TBL–MSE instances belong to a structured distribution with a planted equilibrium solution and explicit topological constraints and therefore do not follow the same distribution as uniform random $k$-SAT. Accordingly, these critical ratios are used only as a design reference for selecting the number of TBLs and the clause density; the phase transition of random $k$-SAT is not used as evidence for the computational hardness of the proposed structure. The hardness of the proposed structure is instead supported by the Topology Invariant defined above and the structural hardness analysis of TBL–MSE based on this invariant.

# Topology-Induced Equilibrium-SAT-Based Cryptography

In the preceding sections, we presented a method for generating Equilibrium-CNF instances that share the same Topology Invariant governing hardness using TBL–MSE, analyzed their structural hardness, and experimentally evaluated their search behavior. In this section, we combine the resulting Equilibrium-CNF with Equilibrium-SAT-based cryptography[1] to construct Topology-Induced Equilibrium-SAT-Based Post-Quantum Cryptography.

## *System Parameters and Cryptographic Procedures*

The main system parameters used for public-key generation, encryption, and decryption are defined as follows.

$n$: Number of Boolean variables constituting the Equilibrium-CNF
k: Number of literals in each clause of the Equilibrium-CNF (clause width)
$m$: Multiplicity with which each literal is used in the public key
$e$: Number of clauses randomly selected to generate one Literal Count Spectrum
$b$: Number of plaintext bits encoded in one Literal Count Spectrum
$q$: Number of bits used to represent each literal count in the Spectrum
$s$: Stride determining the connections between columns in MSE
$L$: Topology Invariant corresponding to the minimum non-contractible cycle length maintained during public-key generation

In this work, k directly denotes the clause width of the Equilibrium-CNF. Even k is used for Single-Bit Encryption and Unpartitioned Multi-Bit Encryption, whereas odd k is used for Partitioned Multi-Bit Encryption. The parameters n, k, m, e, b, and q determine the size of the cryptosystem and the generation and encoding of the Literal Count Spectrum, whereas s and L determine the topological structure and hardness of the public keys generated by TBL–MSE.

## *Cryptographic Principle of the Equilibrium-SAT Scheme*

The encryption and decryption procedures in this work are based on the Solution Vector, Literal Count Spectrum, and satisfiability measure defined in Equilibrium-SAT-based cryptography.[1] We briefly describe these core principles before presenting the encryption and decryption procedures.

For $n$ Boolean variables $x_1, \ldots, x_n$, we first define a Solution Vector $V_S$ representing an equilibrium solution. Each Boolean variable $x_i$ gives rise to two complementary literals, $x_i$ and $\neg x_i$. If $x_i$ is included in the equilibrium solution, the values corresponding to $(x_i, \neg x_i)$ are set to $(1, 0)$; if $\neg x_i$ is included, they are set to $(0, 1)$. The Solution Vector is therefore expressed as

$$V_S = [v_1, 1 - v_1, v_2, 1 - v_2, \ldots, v_n, 1 - v_n], \quad v_i \in \{0, 1\}$$

and is used as the private key.

For encryption, $e$ clauses are randomly selected from the clauses constituting the public key. Let $a_i$ and $b_i$ denote the respective numbers of occurrences of the two complementary literals $x_i$ and $\neg x_i$ among the selected clauses. Then,

$$L_S = [a_1, b_1, a_2, b_2, \ldots, a_n, b_n]$$

is defined as the Literal Count Spectrum.

The inner product between the Solution Vector $V_S$ and the Literal Count Spectrum $L_S$,

$$M = V_S \cdot L_S,$$

is computed and defined as the satisfiability measure. $M$ represents the total number of occurrences, among the selected clauses, of literals included in the equilibrium solution.

In this work, Single-Bit Encryption and Unpartitioned Multi-Bit Encryption use $k$-CNF, in which each clause contains $k$ literals with exactly $k/2$ TRUE literals. Partitioned Multi-Bit Encryption uses $k$-CNF, in which each clause contains $k$ literals with exactly $\lfloor k/2 \rfloor$ or $\lceil k/2 \rceil$ TRUE literals; these clauses are divided into the $\lfloor k/2 \rfloor$-TRUE clause group and the $\lceil k/2 \rceil$-TRUE clause group, respectively.

For a valid Literal Count Spectrum generated by selecting e clauses from an even-width Equilibrium-CNF, the satisfiability measure is

$$M_0 = (k/2)e.$$

Using these structures, the encryption methods are classified into Single-Bit Encryption, Unpartitioned Multi-Bit Encryption, and Partitioned Multi-Bit Encryption.

### *Single-Bit Encryption*

In Single-Bit Encryption, $e$ clauses are randomly selected from the public key to generate a Literal Count Spectrum, and the counts of two complementary literals corresponding to a selected variable are used to encode plaintext 0 or 1.

To encrypt plaintext 1, a pair of complementary literals having equal counts is selected, and the two counts are exchanged. In this case, the satisfiability measure remains at the reference value $M_0$. To encrypt plaintext 0, a pair having different counts is selected and exchanged, causing the satisfiability measure to differ from $M_0$.[1]

The count-exchange operation is also performed for plaintext 1 to minimize differences in the computational pattern or computational cost of the encryption procedure depending on the plaintext value, thereby reducing potential side-channel leakage arising from such differences.

Accordingly, during decryption, if

$$M = M_0,$$

the plaintext is recovered as 1; otherwise, it is recovered as 0.

### *Unpartitioned Multi-Bit Encryption*

Unpartitioned Multi-Bit Encryption uses the count difference between a literal and its complementary literal to encode $b$ plaintext bits in a single Literal Count Spectrum.[1]

For this purpose, $2^b$ variables are selected such that the count differences between the two complementary literals corresponding to these variables take distinct values from 0 to $2^b - 1$. The system parameters are chosen to satisfy

$$2^b \leq m.$$

Representing the $b$-bit plaintext as an integer $p$,

$$0 \leq p < 2^b,$$

the two counts corresponding to the variable whose complementary literals have a count difference of $p$ are exchanged, thereby encoding $p$.

Because the encryptor does not know which of the two complementary literals is included in the equilibrium solution, the satisfiability measure after the exchange is either

$$M = M_0 + p$$

or

$$M = M_0 - p.$$

The plaintext integer is therefore recovered as

$$p = | M - M_0 |,$$

from which the original $b$-bit plaintext is obtained.

### *Partitioned Multi-Bit Encryption*

Partitioned Multi-Bit Encryption divides the $k$-CNF public key into a $\lfloor k/2 \rfloor$-TRUE clause group and a $\lceil k/2 \rceil$-TRUE clause group and encodes $b$ plaintext bits in a single Literal Count Spectrum using the numbers of clauses selected from the two groups.[1]

Representing the $b$-bit plaintext as an integer $p$,

$$0 \leq p < 2^b,$$

we set

$$e = 2^b.$$

To encrypt $p$, $p$ clauses are randomly selected from the $\lfloor k/2 \rfloor$-TRUE clause group and $e - p$ clauses from the $\lceil k/2 \rceil$-TRUE clause group to generate a single Literal Count Spectrum.

The resulting satisfiability measure is

$$M = (\lfloor k/2 \rfloor)p + (\lceil k/2 \rceil)(e - p),$$

which gives

$$M = (\lceil k/2 \rceil)e - p.$$

Therefore,

$$p = (\lceil k/2 \rceil)e - M$$

directly recovers $p$, from which the original $b$-bit plaintext is obtained.

Thus, Single-Bit Encryption and Unpartitioned Multi-Bit Encryption encode plaintexts by exchanging the counts of complementary literals, whereas Partitioned Multi-Bit Encryption encodes plaintexts through the numbers of clauses selected from the two clause groups. In this work, these Literal Count Spectrum-based encryption and decryption mechanisms are combined with TBL–MSE-based public-key generation and a ciphertext validity mechanism.

### *Key Generation*

**Input:** system parameters $n, k, m, e, b, q, s, L$

**Output:** public key $pk$, private key $sk$

1. Set the number of Boolean variables $n$, clause width $k$, literal multiplicity $m$, MSE stride $s$, and Topology Invariant $L$ according to the system parameters.

2. Generate a random equilibrium solution $\sigma$ for the $n$ Boolean variables and construct the corresponding Solution Vector $V_S$ as the private key. The literals included in the equilibrium solution $\sigma$ constitute the Dominant Literal Group.

3. Randomly permute the literals in the Dominant Literal Group and place them at the Dominant Literal positions of the TBL. Place the complementary literal corresponding to each Dominant Literal according to the TBL connection rules to construct the TBL.

4. Construct a Dual-TBL or Multi-TBL according to the selected configuration and apply MSE with stride $s$ to generate an Equilibrium-CNF having Topology Invariant $L$.

5. Randomize the order of the generated Equilibrium-CNF clauses and the order of literals within each clause to obtain the final public key.

6. Define the public and private keys as

$$pk = F, \; sk = V_S.$$

The TBL node arrangement, complementary-literal connections, Dual-TBL and Multi-TBL constructions, and generation of the Equilibrium-CNF through MSE are described in detail in Supplementary Note 1.

### *Encryption*

**Input**: public key $PK$, plaintext $P$

**Output**: ciphertext $CT$

The plaintext $P$ is encoded into Literal Count Spectra using Single-Bit Encryption, Unpartitioned Multi-Bit Encryption, or Partitioned Multi-Bit Encryption according to the system parameters.

In Single-Bit Encryption, $e$ clauses are randomly selected from the public key to generate a Literal Count Spectrum $L_S$. According to the plaintext bit, a pair of complementary literals whose counts are equal or different is selected, and the two counts are exchanged.

In Unpartitioned Multi-Bit Encryption, $e$ clauses are selected to generate $L_S$, after which the two counts of a complementary literal pair whose count difference is equal to the plaintext value $p$ are exchanged.

In Partitioned Multi-Bit Encryption, according to the plaintext value $p$, $p$ clauses are selected from the $\lfloor k/2 \rfloor$-TRUE clause group and $e - p$ clauses are selected from the $\lceil k/2 \rceil$-TRUE clause group to generate $LS$.

Each count in the Literal Count Spectrum is stored using $q$ bits. During encryption, all literal counts $c_i$ generated from the selected clauses are checked to ensure that

$$c_i < 2^q.$$

If any count falls outside this range, the selected clause set is discarded and a new clause set is randomly selected. For the representative parameters used in this paper, $q = 4$; therefore, each count is restricted to the range $0$–$15$ and is represented by a single 4-bit nibble. This rejection-sampling condition limits the representation range of the ciphertext Spectrum independently of the literal multiplicity $m$ in the entire public key.

For ciphertext-validity verification, a hash/tag of the plaintext $P$ is computed as

$$\tau = H(P),$$

and $\tau$ is also encoded using the same Spectrum-encoding principle. The Literal Count Spectra encoding the plaintext $P$ and the validity tag $\tau$ are combined to form the final ciphertext $CT$.

### *Decryption*

**Input:** private key $sk$, ciphertext $ct$

**Output:** plaintext $P$ or $\perp$

The receiver computes the inner product between the private-key Solution Vector $V_S$ and the Literal Count Spectrum $L_S$ contained in the ciphertext to obtain the satisfiability measure

$$M = V_S \cdot L_S.$$

For Single-Bit Encryption, the plaintext is recovered as 1 if $M = M_0$, and as 0 otherwise.

For Unpartitioned Multi-Bit Encryption, the plaintext is recovered from

$$p = | M - M_0 |.$$

For Partitioned Multi-Bit Encryption, the plaintext is recovered from

$$p = (\lceil k/2 \rceil)e - M.$$

The verification value $\tau'$ contained in the ciphertext is recovered in the same manner, and

$$\hat{\tau} = H(P')$$

is computed from the recovered plaintext $P'$. If

$$\hat{\tau} = \tau',$$

the ciphertext is accepted as valid and $P'$ is output. Otherwise, the ciphertext is rejected and

$$\perp$$

is output.

This ciphertext validity mechanism provides a means of detecting manipulated ciphertexts during decryption. Its security against chosen-ciphertext attacks is analyzed separately in the Cryptographic Security section.

# Cryptographic Security

The proposed cryptosystem establishes distinct computational asymmetries in the Topology Layer and the Spectrum Layer. We first describe the roles of these two layers and the Dual Computational Asymmetry formed by them. We then analyze security against chosen-plaintext and chosen-ciphertext attacks from the perspectives of IND-CPA and IND-CCA, respectively, and finally discuss the relationship between the structural parameters of TBL–MSE and the security level.

## *Topology and Spectrum Layers: Dual Computational Asymmetry*

In the Topology Layer, TBL–MSE is used to generate the Equilibrium-CNF that serves as the public key and the equilibrium solution corresponding to the private key. Generating the public key from the equilibrium solution according to the prescribed TBL–MSE generation rules can be performed efficiently. In contrast, recovering the original TBL–MSE topology and the corresponding equilibrium solution from the randomly ordered clauses and literals of the public key requires solving the topological search problem analyzed in the preceding sections. The Topology Layer therefore establishes a Topology Computational Asymmetry between the public and private keys.

In the Spectrum Layer, a subset of the clauses constituting the public key is randomly selected, and a Literal Count Spectrum is generated by counting the occurrences of each literal in the selected clauses. Because a different set of clauses can be selected for each encryption, different Spectra can be generated from the same public key. Generating a Spectrum from the public key can be performed efficiently, whereas identifying which clauses were used for encryption from an observed Spectrum and recovering the complementary orientation corresponding to the plaintext constitute a separate computational problem. The Spectrum Layer therefore establishes a Spectrum Computational Asymmetry between the plaintext and ciphertext.

Consequently, the proposed cryptosystem establishes Topology Computational Asymmetry between the public and private keys and Spectrum Computational Asymmetry between the plaintext and ciphertext in distinct computational layers. That is, recovering the private key from the public key and recovering plaintext information from the ciphertext constitute different computational problems. We refer to this two-layer structure as Dual Computational Asymmetry.

## *IND-CPA Security Analysis*

From the perspective of IND-CPA (Indistinguishability under Chosen-Plaintext Attack) security, if an adversary can distinguish, with non-negligible advantage, between different Literal Count Spectrum distributions generated by encoding different plaintexts, this distinguishing capability can be exploited to recover the relative orientations of complementary literals hidden within the Spectrum.

In this work, we formalize the IND-CPA distinguishing problem as the Literal Count Spectrum Distinguishing Problem and construct a reduction to the solution-recovery problem, showing that if such a distinguishing capability exists, it can be used to recover the hidden equilibrium solution, corresponding to the private key, of Equilibrium-SAT.

If an adversary can identify statistical or structural differences between ciphertext Spectra corresponding to arbitrary plaintexts, this distinguishing capability can be used to progressively recover the complementary relationships among variables in the public key and their corresponding hidden orientation information.

Under the specified ciphertext-distribution condition and the computational-hardness assumption of the underlying Equilibrium-SAT problem, this reduction supports the IND-CPA security claim of the proposed cryptosystem. The detailed security reduction and the conditions under which it holds are presented in Supplementary Note 5.

### *IND-CCA Extension and Ciphertext-Validity Mechanism*

In an IND-CCA (Indistinguishability under Chosen-Ciphertext Attack) setting, an adversary may submit malformed or manipulated ciphertexts to a decryption oracle and attempt to obtain additional secret information from the resulting decryption outputs or error responses.

To defend against such attacks, the proposed cryptosystem employs the Ciphertext-Validity Mechanism based on the Message–Tag Consistency Check defined in the preceding section. During encryption, a verification hash/tag

$$\tau = H(P)$$

is computed from the plaintext $P$ and encoded into the ciphertext using the same Spectrum encoding principle as that used for the plaintext. During decryption, the plaintext $P'$ and verification value $\tau'$ are recovered using the private key $V_S$, after which

$$\hat{\tau} = H(P')$$

is computed. The recovered plaintext $P'$ is returned only if $\hat{\tau} = \tau'$. Otherwise, the ciphertext is treated as invalid and the decryption-failure symbol $\perp$ is returned.

In the proposed cryptosystem, the private key $V_S$ is used in the inner-product computation with the Literal Count Spectrum during decryption, but the value returned by a valid decryption is the recovered plaintext $P'$; neither the private key itself nor information directly representing the private key is included in the decryption output. Furthermore, because Equilibrium-SAT decryption is deterministic for a given Spectrum and private key, ciphertext validity can be checked without generating new randomness and reconstructing the ciphertext. Instead, validity is determined by checking the consistency between the recovered plaintext $P'$ and the independently recovered verification value $\tau'$. Thus, the proposed scheme directly uses

$$\tau' \stackrel{?}{=} H(P')$$

as the Message–Tag Consistency Check for determining ciphertext validity.

For a structural comparison with the FO transformation used in ML-KEM, ML-KEM applies a Fujisaki–Okamoto (FO)-type transformation to the underlying public-key encryption (PKE) scheme and uses re-encryption, or a ciphertext consistency check, in which randomness is regenerated from the recovered message during decapsulation, the ciphertext is reconstructed, and the reconstructed ciphertext is compared with the received ciphertext. In contrast, in the proposed scheme, the decryption output does not contain the private key itself, and consistency between the deterministically recovered plaintext and the verification tag can be checked directly. Therefore, ciphertext validity is checked without reconstructing the ciphertext. Accordingly, whereas ML-KEM verifies consistency between the reconstructed and received ciphertexts, the proposed scheme employs a Message–Tag Consistency Check that verifies consistency between the recovered plaintext and the recovered tag.

However, the fact that the decryption output does not directly contain private-key information and that a Message–Tag Consistency Check is performed does not by itself automatically establish full IND-CCA security. IND-CCA security additionally requires showing that an adversary cannot obtain meaningful information about the private key or plaintext from the accept/reject behavior of the decryption oracle on manipulated ciphertexts. Accordingly, we explicitly consider conditions including the Random Oracle Assumption (ROA) for the hash function, consistent rejection behavior for malformed ciphertexts, and prevention of side-channel leakage during decryption. A detailed security analysis is presented in Supplementary Note 6.

### *Parameter Selection and Security Level Estimation*

The security parameters of TBL–MSE are not determined solely by the bit length n of the private key. Given a public E-kSAT instance, an attacker must identify the globally consistent complementary equilibrium solution pair among the possible local equilibrium states, while these local choices are globally coupled through the TBL–MSE topology. The Topology Invariant L specifies the minimum structural scale required to establish global consistency.

Supplementary Note 7 defines a combinatorial security scale for equilibrium solution recovery based on this structure and estimates the number of variables required to achieve target security scales for E-3SAT through E-6SAT. Under this model, the estimated numbers of variables required for a 256-bit combinatorial scale are approximately 243 for E-3SAT, 324 for E-4SAT, 193 for E-5SAT, and 232 for E-6SAT. Since E-5SAT requires the smallest number of variables under this model, E-5SAT is used as the representative example in the size comparison below.

An attacker may also relax the equilibrium condition to the conventional SAT condition and first search for an arbitrary relaxed solution rather than directly satisfying the equilibrium condition. Supplementary Note 7 analyzes this case separately using a relaxed SAT solution search model. The resulting value is not a lower bound on the actual runtime of a SAT solver, but rather an independent-sampling-based combinatorial scale derived from the local-state probability of conventional SAT.

Under the equilibrium solution recovery model, the numbers of variables required for the 256-bit and 512-bit combinatorial scales of E-5SAT are estimated to be approximately 193 and 386, respectively. Accordingly, for the size comparison, we use the implementation-friendly power-of-two values $n = 256$ and $n = 512$, which exceed these estimates, as representative parameter sets. Here, $n = 256$ and $n = 512$ denote the numbers of variables and do not imply that 256-bit or 512-bit concrete security, respectively, has been established.

For the representative E-5SAT parameter set, we use $t = 4$, $k = 5$, $m = 20$, $b = 10$, and $q = 4$. For Equilibrium k-SAT constructed using $t$ TBLs, the clause-to-variable ratio is $2t$, and therefore the total number of clauses $c$ is

$$c = 2tn.$$

Each clause consists of $k$ literals, and each literal is represented using $\log_2 n$ bits for the variable index and one bit for its sign. The public-key size is therefore

$$PK = [2tnk(log_2 n + 1)] / 8 \, bytes$$

The private key is represented by an n-bit equilibrium Solution Vector and therefore has size

$$SK = n / 8 \, bytes$$

A Literal Count Spectrum consists of a total of $2n$ counts corresponding to the positive and negative literals of the $n$ variables. Since each count is represented using $q$ bits, the size of one Spectrum is

$$CT(block) = 2nq / 8 \, bytes$$

Since one Spectrum encrypts a b-bit plaintext block, the number of Spectra required to encrypt a B-bit plaintext and the resulting total ciphertext size are, respectively,

$$N = \lceil \frac{B}{b} \rceil$$

and

$$CT(B) = \frac{2nq}{8} \times \lceil \frac{B}{b} \rceil \, bytes$$

In the present implementation, $q = 4$ is used so that each literal count is represented by a single 4-bit nibble. A Spectrum is first generated by randomly selecting $e$ clauses. If any literal count is greater than or equal to $2^q = 16$, the selected clause subset is discarded and a new subset is randomly selected. Consequently, every count stored in an actual ciphertext is restricted to the range 0–15.

For a 256-bit plaintext with $b = 10$ and $q = 4$, the required number of Spectra is

$$N = \lceil \frac{256}{10} \rceil = 26$$

and therefore

$$CT(256) = 26n \; bytes$$

For the representative E-5SAT parameters $t = 4$ and $k = 5$, the public-key size becomes $5n(\log_2 n + 1)$ bytes. Thus, the public-key sizes are 11,520 bytes for $n = 256$ and 25,600 bytes for $n = 512$. The corresponding ciphertext sizes for a 256-bit plaintext are 6,656 bytes and 13,312 bytes, respectively, while the private-key sizes are 32 bytes and 64 bytes.

**Table 1. Representative parameter sizes of E-5SAT and ML-KEM.**

| Scheme | Representative parameter | Private key | Public key | Ciphertext* |
| --- | --- | --- | --- | --- |
| E-5SAT ($n = 256$) | $t = 4, k = 5, m = 20, b = 10, q = 4$ | 32 B | 11,520 B | 6,656 B |
| E-5SAT ($n = 512$) | $t = 4, k = 5, m = 20, b = 10, q = 4$ | 64 B | 25,600 B | 13,312 B |
| ML-KEM-512 | NIST parameter set | 1,632 B | 800 B | 768 B |
| ML-KEM-768 | NIST parameter set | 2,400 B | 1,184 B | 1,088 B |
| ML-KEM-1024 | NIST parameter set | 3,168 B | 1,568 B | 1,568 B |

* E-5SAT ciphertext size is calculated for a 256-bit plaintext using 10-bit Partitioned Multi-Bit Encryption. The final partial block is padded, so 26 Spectrum blocks are used. Security scales are combinatorial estimates from Supplementary Note 7 and do not assert concrete-security equivalence to ML-KEM.

For the representative E-5SAT parameters, the private-key representation is approximately 25–99 times smaller than the ML-KEM decapsulation key, depending on the parameter pair being compared. In contrast, the public-key and ciphertext representations for a 256-bit plaintext are approximately 7–32 times and 4–17 times larger, respectively. These representative parameters therefore exhibit a clear storage trade-off: they provide a very small private key and noise-free deterministic decryption at the cost of relatively larger public-key and ciphertext representations.

The security-scale values in Supplementary Note 7 are combinatorial estimates based on the local equilibrium-state model of TBL–MSE. Determining the actual concrete security requires separate cryptanalysis, including structural attacks, SAT/E-SAT solvers, time–memory trade-off attacks, and quantum search.

# Extensions

In conventional public-key cryptography, a public key and its corresponding private key form a single key pair, and encryption and decryption operations are defined around this correspondence. The same basic structure is used in KEMs. For example, ML-KEM KeyGen generates an encapsulation key and a corresponding decapsulation key.

This one-to-one key-pair structure is a standard construction in public-key cryptography for clearly defining operations performed with a public key and the corresponding inverse operations performed with a private key, as well as for analyzing their security. However, this does not imply that multiple participants are inherently prevented from jointly performing the function of a private key; such functionality can be achieved through separate distributed protocols such as threshold cryptography.[19]

## *Cooperative Decryption*

In the proposed cryptosystem, the decryption operation is expressed as an inner-product computation between the Solution Vector and the Literal Count Spectrum. The decryption operation can therefore be divided into multiple parts by exploiting the additive decomposition of the inner product.

If the Solution Vector and Literal Count Spectrum are partitioned into $t$ corresponding parts as

$$V_S = \left(V_S^{(1)}, V_S^{(2)}, \ldots, V_S^{(t)}\right)$$

and

$$L_S = \left(L_S^{(1)}, L_S^{(2)}, \ldots, L_S^{(t)}\right),$$

respectively, the overall satisfiability measure can be computed as

$$M = V_S \cdot L_S = \sum_{j=1}^{t} V_S^{(j)} \cdot L_S^{(j)} = \sum_{j=1}^{t} M_j .$$

Thus, each participant $j$ computes only the partial inner-product value $M_j$ corresponding to its partial key $V_S^{(j)}$, and these values can be combined to recover the overall satisfiability measure $M$ and the final plaintext. This structure enables an extension to Cooperative Decryption, in which multiple participants jointly participate in decryption without any single participant directly using the entire Solution Vector.

This structure differs from the basic key-pair interface of standard ML-KEM. In ML-KEM, the decapsulation key corresponding to an encapsulation key is used as an input to Decaps, whereas in the proposed scheme, the inner-product computation required for decryption can be decomposed into multiple parts and their results combined within the linear representation of the cryptosystem. This distinction does not imply any limitation in the security or functionality of ML-KEM; rather, it reflects a structural property of the decryption function of the proposed cryptosystem that allows cooperative or distributed decryption to be constructed.

However, such partitioning alone does not automatically establish threshold security. The information revealed by individual partial keys and partial inner-product values, information leakage during communication among participants, and security against collusion among multiple participants must be analyzed separately from the security of the underlying public-key cryptosystem.

### *Hierarchical Cryptography*

By hierarchically organizing the partitioning and combination of partial keys, the proposed scheme can be extended to Hierarchical Cryptography, in which higher- and lower-level participants compute different partial satisfiability measures and combine them according to a predefined hierarchical structure to obtain the final decryption result.

In this case, the information revealed by the partial keys and intermediate values assigned to each level, the authorization relationships among hierarchical levels, and security against collusion among participants must likewise be analyzed under a separate security model.

### *Homomorphic Extension*

Because the relationship between the Literal Count Spectrum and the satisfiability measure has a linear structure based on an inner product, an extension to Additive Homomorphism can be considered by exploiting this linearity.[20] In particular, by defining how operations on Spectra correspond to the linear inner-product computation performed during decryption, addition in the ciphertext domain can be related to the corresponding operation after decryption.

For multiplication, the same property does not follow from linearity alone. However, an extension to homomorphic operations with limited multiplicative depth can be considered through a separate construction that uses the Equilibrium structure to restrict the generation and retention of the monomials required during computation. The specific operation definitions, conditions, and limitations of this Homomorphic Extension are presented in Supplementary Note 8.

# Comparison with Existing Post-Quantum Cryptography

The proposed scheme is not intended to replace existing post-quantum public-key cryptography or to claim practical superiority over existing approaches. Rather, its objective is to introduce a new design principle for establishing computational asymmetry in public-key cryptography.

Current PQC has evolved on the basis of different computational problems involving lattices, error-correcting codes, hash functions, and other mathematical structures. Among these approaches, probabilistic noise plays an important role in lattice-based cryptography by making it difficult to recover secret information from publicly available algebraic relations, whereas code-based cryptography relies on the computational difficulty of decoding codewords containing errors. In contrast, the proposed scheme does not introduce probabilistic noise into the encryption and decryption processes, but instead establishes computational asymmetry using the topology formed by TBL–MSE together with the logical constraints of Equilibrium-SAT.[5,7,9]

In particular, the proposed scheme separates public-key generation and information encoding into two distinct computational layers. In the Topology Layer, the Topology Invariant formed by TBL–MSE is used to structurally control the hardness of the public-key generation distribution and to establish Topology Computational Asymmetry between the public and private keys. In the Spectrum Layer, a Literal Count Spectrum is generated from clauses of the public key, establishing Spectrum Computational Asymmetry between the plaintext and ciphertext. A comparison of these design characteristics with representative approaches in existing PQC is presented in Table 2.

The most important distinction in this comparison is not simply whether noise is used. In the proposed scheme, a Topology Invariant is imposed on the public-key generation distribution itself, and TBL–MSE is used as a Topology-Induced Hardness Filter. In addition, the computational asymmetries between the public and private keys and between the plaintext and ciphertext are established in two distinct computational layers, the Topology Layer and the Spectrum Layer, respectively.

The encryption and decryption processes also do not use probabilistic noise or approximate decryption. For correctly generated keys and ciphertexts, the plaintext is recovered through the deterministic relationship between the Solution Vector and the Literal Count Spectrum. Thus, the noise-free property of the proposed scheme does not simply mean that noise has been removed; rather, it represents a design distinction in which the role of establishing computational asymmetry is assigned to the topology and Spectrum structure instead of noise.

However, these structural differences do not imply that the proposed scheme is cryptographically or practically superior to existing PQC. Standardized PQC algorithms have undergone extensive public cryptanalysis and implementation validation, whereas the proposed scheme is a new cryptographic construction that requires further theoretical analysis, implementation evaluation, and public cryptanalysis.

Table 2. Comparison of PQC Design Characteristics

| Design Characteristic | Lattice-Based PQC | Code-Based PQC | Proposed Scheme |
| --- | --- | --- | --- |
| Underlying computational problem | Computational problems on lattices | Code-decoding problems | Equilibrium-SAT and HC-based topology |
| Computational asymmetry | Algebraic hardness and noise | Decoding hardness and errors | Dual computational asymmetry based on Topology + Spectrum |
| Public-key generation distribution | Determined by scheme-specific parameters and generation algorithms | Determined by code structures and generation algorithms | Structurally constrained to share the Topology Invariant $\boldsymbol{L}$ |
| Hardness Filter | No separate TBL–MSE-type structure | No separate TBL–MSE-type structure | TBL–MSE used as a Topology-Induced Hardness Filter |
| Noise/Error | Used in major schemes | Errors play a central role | No probabilistic noise/error used in encryption or decryption |
| Ciphertext representation | Algebraic vectors, polynomials, etc. | Error-containing code-based representations | Literal Count Spectrum |
| Core decryption operation | Algebraic recovery using secret information | Decoding using secret code structure | Inner-product computation between the Solution Vector and Spectrum |
| Decryption failure for correctly generated ciphertexts | Possible depending on the scheme and parameters | Possible depending on the scheme | Does not occur |
| Major hardness-related parameters | Lattice dimension, modulus, noise, etc. | Code length, dimension, error weight, etc. | Topology Invariant $\boldsymbol{L}$, clause structure, multiplicity |
| Cooperative/Hierarchical Extension | Requires a separate distributed construction | Requires a separate distributed construction | Structural extension through combination of partial inner products |
| Homomorphic Extension | Can be constructed through separate HE constructions | Requires a construction separate from basic PKE/KEM | Additive extension can be considered using the linearity of the Spectrum |

# Discussion

Through the constructions described above, Topology-Induced Equilibrium-SAT-Based Post-Quantum Cryptography exhibits three key characteristics.

First, by using TBL–MSE to restrict the public-key generation distribution to a family of instances sharing the same Topology Invariant that characterizes hardness, the proposed scheme provides a structural public-key generation method for establishing average-case hardness.

Second, it establishes Dual Computational Asymmetry on distinct mathematical foundations: the public-key–private-key relationship is protected by topology, whereas the plaintext–ciphertext relationship is protected by the Literal Count Spectrum.

Third, because no noise is used in the encryption and decryption processes, decryption failure does not occur for correctly generated keys and ciphertexts. At the same time, the scheme maintains a simple encryption and decryption structure while providing the potential for extension to Cooperative Decryption, Hierarchical Cryptography, and Homomorphic Extension.

In this paper, we proposed a topology-based structural public-key generation method to address the hardness of the public-key generation distribution, an issue that had not been sufficiently addressed in the existing Equilibrium-SAT-based public-key cryptosystem. TBL–MSE couples the local logical constraints of Equilibrium-SAT with a global cyclic topology and structurally constrains the generation distribution so that the generated public-key instances share the same Topology Invariant governing hardness. Through this construction, we introduced a Topology-Induced Hardness Filter that combines the Noise-Free Exact Cryptography of Equilibrium-SAT with a structurally constrained public-key generation distribution.

Under this structure, the probability of generating additional equilibrium solutions decreases exponentially with system size, whereas the structural candidate search space for identifying the correct global solution grows exponentially with the Topology Invariant L. Thus, TBL–MSE simultaneously suppresses the solution space and expands the global search space, providing two complementary structural properties that form a key basis for the hardness of the proposed public-key generation distribution.

The broader significance of this work lies in providing a structural approach to one of the fundamental challenges in applying NP-hard problems to public-key cryptography: how to exclude the generation of easy instances. NP-hardness guarantees the existence of computationally hard instances in the worst case, but it does not guarantee that each instance produced during public-key generation is cryptographically hard. Therefore, using an NP-hard problem as a hardness foundation for public-key cryptography requires more than simply selecting a hard problem; the generation distribution itself must be controlled so that the generation of easy instances is suppressed and instances sharing consistent hardness properties are continuously produced. The Topology-Induced Hardness Filter proposed in this work structurally constrains the generation distribution so that public-key instances share the same Topology Invariant, thereby bridging the gap between the worst-case hardness of an NP-hard problem and the actual public-key generation distribution.

The central conclusion of this work is that computational asymmetry in public-key cryptography need not rely exclusively on probabilistic noise. By integrating a Topology-Induced Hardness Filter, Dual Computational Asymmetry, and Noise-Free Exact Cryptography within a single framework, Topology-Induced Equilibrium-SAT-Based Post-Quantum Cryptography presents a new post-quantum cryptographic design paradigm in which deterministic topology serves as a structural source of computational asymmetry.

Supplementary Information for

# Topology-Induced Equilibrium-SAT-Based Post-Quantum Cryptography

This PDF file contains the following Supplementary Notes (SN):

# Supplementary Note 1

## E-3SAT Generation Procedure Using the TBL-MSE Structure

Because adjacent columns use the same variable for a complementary literal and a dominant literal, the stride length must be set to at least 2. Accordingly, actual public-key generation applies a coprimality condition, together with a sufficient number of columns, so that the stride orbit is not trapped in a short period. For an intuitive illustration of the generation procedure itself, we use below a toy example with four columns and stride length 2. This $C=4$, $s=2$ example is intended only to illustrate literal placement and clause generation by MSE; it is not an example satisfying the coprimality and Topology Invariant conditions required for actual security parameters.

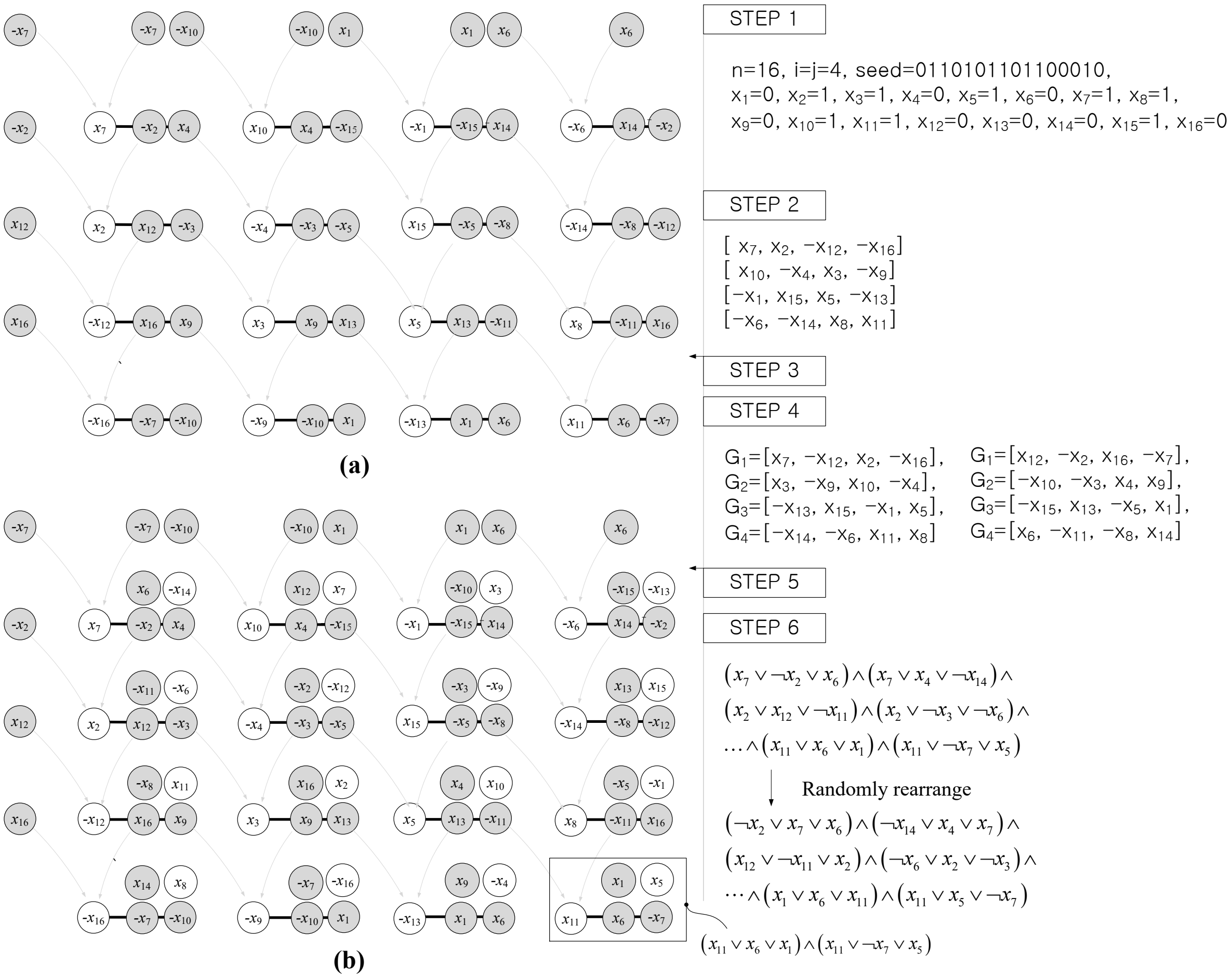

Figure SI1. Example of E-3SAT instance generation using the TBL-MSE procedure. TBL placement of literals and complementary literals according to the input bit string, insertion of additional literals using the MSE stride, construction of 3-literal clauses, and random permutation of literals within each clause.

## Method 1. 3CNF Generation Using TBL and MSE

Select an arbitrary n-bit string ($n=i \times j$, where $i$ is the level size and $j$ is the column count), and assign one variable to each bit.

Using the variables generated in step 1), construct a set of $n$ literals that evaluate to TRUE. Apply a random permutation to the generated literal set and divide it into column-wise groups.

Take the $n$ literals generated in step 2) one by one and place them at the dominant-literal positions in Fig. SI1a; at each complementary-literal position, insert the complement of the corresponding dominant literal.

For every group generated in step 2), convert all literals to their complements to form the corresponding group, and randomly permute the literal order within each corresponding group. If the same variable occupies the same position in an original group from step 2) and its corresponding group, reshuffle the corresponding group to prevent a literal and its complement for one variable from being placed at the same position.

Set the stride length $s$ (e.g., $s=2$). Draw one literal from a group generated in step 2) and one from its corresponding group generated in step 4), randomly select a node in the column located stride $s$ away, and insert all TRUE literals at a fixed position (left or right). In Fig. SI1b, TRUE literals are placed on the right.

After extracting clauses from all nodes, randomly permute the order of the three literals in each clause so that the structural role of each literal is difficult to infer from the positions of the dominant literal, complementary literal, and MSE-inserted literal.

When generating a CNF using Dual TBL, construct a set of $n$ literals that evaluate to FALSE and repeat steps 3)-6). Combine the CNFs extracted from the two TBLs to obtain the final Dual-TBL-MSE CNF. In a Multi-TBL extension using three or more TBLs, the same generation principle is repeatedly applied to each additional TBL.

# Supplementary Note 2

## Recovery of the TBL-HC4 Cyclic Path from an E-3SAT Solution

The relationship considered in this section is not a standard many-one reduction that transforms an arbitrary HC4 instance into an E-3SAT instance. Rather, we establish a solution-recovery correspondence within the TBL-MSE generated family: if an E-3SAT equilibrium solution can be recovered, then the global directional structure of the pre-MSE TBL can be reconstructed from that solution, and the corresponding TBL-HC4 cyclic path can be traced along the recovered directional structure.

Therefore, to show that MSE couples the global direction-selection problem of the pre-MSE TBL to E-3SAT solution search, it is sufficient to establish two steps. First, the directional information of the pre-MSE TBL must be recoverable from an E-3SAT equilibrium solution. Second, the corresponding TBL-HC4 cyclic path must be traceable along the recovered directional information.

Let $σ$ be an equilibrium solution of E-3SAT. Applying $σ$ to each E-3SAT clause classifies every clause as either TTF or TFF.

Each clause of the pre-MSE TBL has the form TF. If MSE adds one auxiliary literal so that TF+T=TTF, the unique FALSE literal in TTF cannot be the added auxiliary literal and therefore belongs to the pre-MSE TBL. Symmetrically, when TF+F=TFF, the unique TRUE literal in TFF belongs to the pre-MSE TBL. Thus, given the equilibrium solution $σ$, one can identify in each E-3SAT clause the minority literal that represents directional information of the pre-MSE TBL. This minority literal provides the basic information for recovering the pre-MSE TBL direction.

Each TBL node corresponds to two E-3SAT clauses represented as TTF and TFF, respectively, under the reference solution. To establish a one-to-one correspondence between TBL nodes and clauses, one consistently eliminates one clause of the same type from the two clauses corresponding to every node. Because an equilibrium solution and its global complement form a complementary solution pair, the subsequent direction-recovery procedure can be defined symmetrically regardless of whether the TTF or TFF type is retained.

First consider eliminating the TFF clauses and retaining only TTF clauses. Then each TBL node corresponds to exactly one TTF clause, establishing a one-to-one correspondence between TBL nodes and the remaining clauses.

Under the TTF representation, the direction of the TBL can be traced sequentially using the minority literal, which is the unique FALSE literal of each clause, together with the complementary connection. Given an incoming connection to the current node, the next node is determined by following the complementary connection of the newly identified minority literal in the TTF clause corresponding to that node. Repeating the same rule at each subsequent node sequentially recovers the directional choice at every node.

$$\mathrm{F_i \rightarrow T_j \rightarrow F_j \rightarrow T_k \rightarrow \cdots}$$

Repeating this procedure reconstructs the global directional connectivity of the pre-MSE TBL, and the corresponding TBL-HC4 cyclic path can then be traced by following these directional connections in the TBL construction.

Conversely, if the TTF clauses are eliminated and only TFF clauses are retained, the same argument applies symmetrically. In this case, the unique TRUE literal in each TFF clause becomes the minority literal, and the global direction of the pre-MSE TBL is recovered by determining the next node through its complementary connection.

$$\mathrm{T_i \rightarrow F_j \rightarrow T_j \rightarrow F_k \rightarrow \cdots}$$

The TTF and TFF representations correspond to each other under global complementation. Therefore, tracing directions from either representation corresponds to the same global connectivity structure of the pre-MSE TBL and consequently describes the same TBL-HC4 cyclic structure.

Thus, the following solution-recovery correspondence holds within the TBL-MSE generated family.

E-3SAT equilibrium solution recovery<br>
⇓<br>
pre-MSE TBL direction recovery<br>
⇓<br>
TBL-HC4 cycle-path recovery

This correspondence clarifies the computational role of MSE. MSE does not create a new Hamiltonian-cycle hardness; rather, it couples the global direction-selection structure already present in the pre-MSE TBL to the equilibrium assignment, thereby embedding the direction-recovery problem into the solution search of the final E-3SAT instance. Consequently, if an E-3SAT equilibrium solution can be recovered within the TBL-MSE generated family, the global directional structure of the pre-MSE TBL can be reconstructed from that solution, and the corresponding TBL-HC4 cyclic path can be traced along the recovered structure.

# Supplementary Note 3

## Theorem 1: Detailed Analysis of the Exponential Suppression of Additional Equilibrium Solutions

### Analysis of Solution Count

In Equilibrium SAT, a clause violates the equilibrium condition when all three literals are TRUE (T-T-T) or all three are FALSE (F-F-F). In conventional SAT, by contrast, a T-T-T clause satisfies the clause condition, and only an F-F-F clause violates it.

In this case, flipping one dominant literal produces only one violated clause, and violation-repair propagation proceeds along a single path to form a wrapping cycle on the toroidal structure. Because all dominant literals constituting such a cycle can take the same value, an additional SAT solution can be generated.

In a Single TBL with $n=\ell^2$, there are $\ell$ mutually independent wrapping cycles in the column direction. In a Dual-TBL, however, the two lattices are coupled through literal-complement relations, so these loops become coupled and most relaxed solutions are eliminated by the global compatibility condition.

We now estimate how rapidly these relaxed solutions disappear as the system size increases.

Assume that a planted solution is placed in the Dual-TBL-MSE structure and each dominant literal is independently flipped. For a new relaxed solution to be generated, a horizontal wrapping cycle of length $\ell$ must form in at least one TBL, and the same flip set must form the same wrapping cycle in the other TBL.

At each propagation step, only one specific orientation among the states of the two literals (A,B) preserves correct propagation, giving a per-step success probability of 1/4. Therefore, the probability that a wrapping cycle of length $\ell$ is formed is

$$\left(\frac{1}{4}\right)^{\ell-1}$$

This gives

At the final step, the path must additionally return to the starting row to close the cycle, contributing a closure probability of $1/\ell$. Because the starting point may be any node in the lattice, the overall probability of a relaxed solution can be approximated as

$$\mathrm{P_{relaxed}} \approx \frac{\mathrm{n(l+1)}}{\mathrm{l}} \left(\mathrm{P_{flip}}\right)^{\mathrm{l}-1}, \ \mathrm{P_{flip}} = \frac{1}{4}$$

which can be approximated by the expression above.

The calculation above considers only the shortest non-contractible cycles. In a finite system, longer composite cycles can arise through zigzag propagation combining horizontal and vertical paths, and for small $\ell$ these cycles can generate additional relaxed SAT solutions. To incorporate this finite-size effect, we include correction paths of length $\ell+d$ ($d \geq 1$); retaining terms only through $d=3$ yields the following corrected estimate.

$$\mathrm{P_{relaxed}} \approx \sum_{\mathrm{k=l}}^{\mathrm{l+3}} \frac{\mathrm{n(l+1)}}{\mathrm{l}} \left(\mathrm{P_{flip}}\right)^{\mathrm{k-1}}, \quad \mathrm{P_{flip}} = \frac{1}{4}$$

This expression

$$\mathrm{n} \to \infty$$

converges to zero as the system size increases.

Therefore, as the problem size increases, the probability of generating a relaxed solution other than the planted solution and its complement decreases rapidly.

We now calculate the probability of generating an Equilibrium solution rather than merely a relaxed solution.

An Equilibrium solution can be viewed as a relaxed solution that additionally satisfies all equilibrium conditions. We therefore first assume that a relaxed solution is formed and then calculate the probability that the additional required conditions are satisfied.

In relaxed SAT, flipping one dominant literal produces only one violation, so formation of a single cyclic path is sufficient. In Equilibrium SAT, however, as shown in Figure SI2(a), flipping one dominant literal simultaneously creates equilibrium violations in two clauses. Two new dominant literals are therefore flipped and propagation continues.

For an equilibrium solution other than the planted solution and its complement to exist, this secondary propagation must eventually meet the existing flip set and terminate without creating further branches.

Figure SI2(b) shows that if flipped and unflipped dominant literals coexist within one column, the column located stride s away must have the same state. This condition propagates across all columns. Thus, for secondary propagation to terminate in the vertical direction, all columns must be flipped identically or remain unflipped identically.

Because dominant literals located stride $s$ away are used as auxiliary literals, the initially flipped column must in this case propagate continuously along at least $s$ strides. As illustrated in Figure SI2(c), at least $s\ell$ dominant literals must then be flipped.

Therefore, such vertical propagation cannot occur for a minimum-scale additional equilibrium solution with $|F|=O(\ell)$. At this minimum scale, it is sufficient to consider only a horizontal wrapping cycle of length $\ell$.

In this case, the C-literal is already part of the primary propagation path (primary cycle) forming the relaxed solution and is therefore already included in the relaxed-solution probability. The only additional condition required for an equilibrium solution concerns the D-literal that forms the secondary propagation.

In a horizontal wrapping cycle, at each propagation step the D-literal refers to one dominant-literal position determined by the stride. Because the existing flip set contains only the $\ell$ dominant literals constituting the wrapping cycle, the probability at each step that the D-literal refers to a position in the existing flip set, so that secondary propagation is absorbed into the existing propagation, is

$$\frac{1}{\ell}$$

at each step.

Because this condition must hold simultaneously at all $\ell$ steps,

$$\mathrm{P_D} = \left(\frac{1}{\ell}\right)^{\ell}$$

is obtained.

Therefore, the probability of generating an equilibrium solution other than the planted solution and its complement is probability of generating a relaxed solution × probability that all D-literals are absorbed into the existing propagation and is given by their product.

These results are summarized in the following theorem.

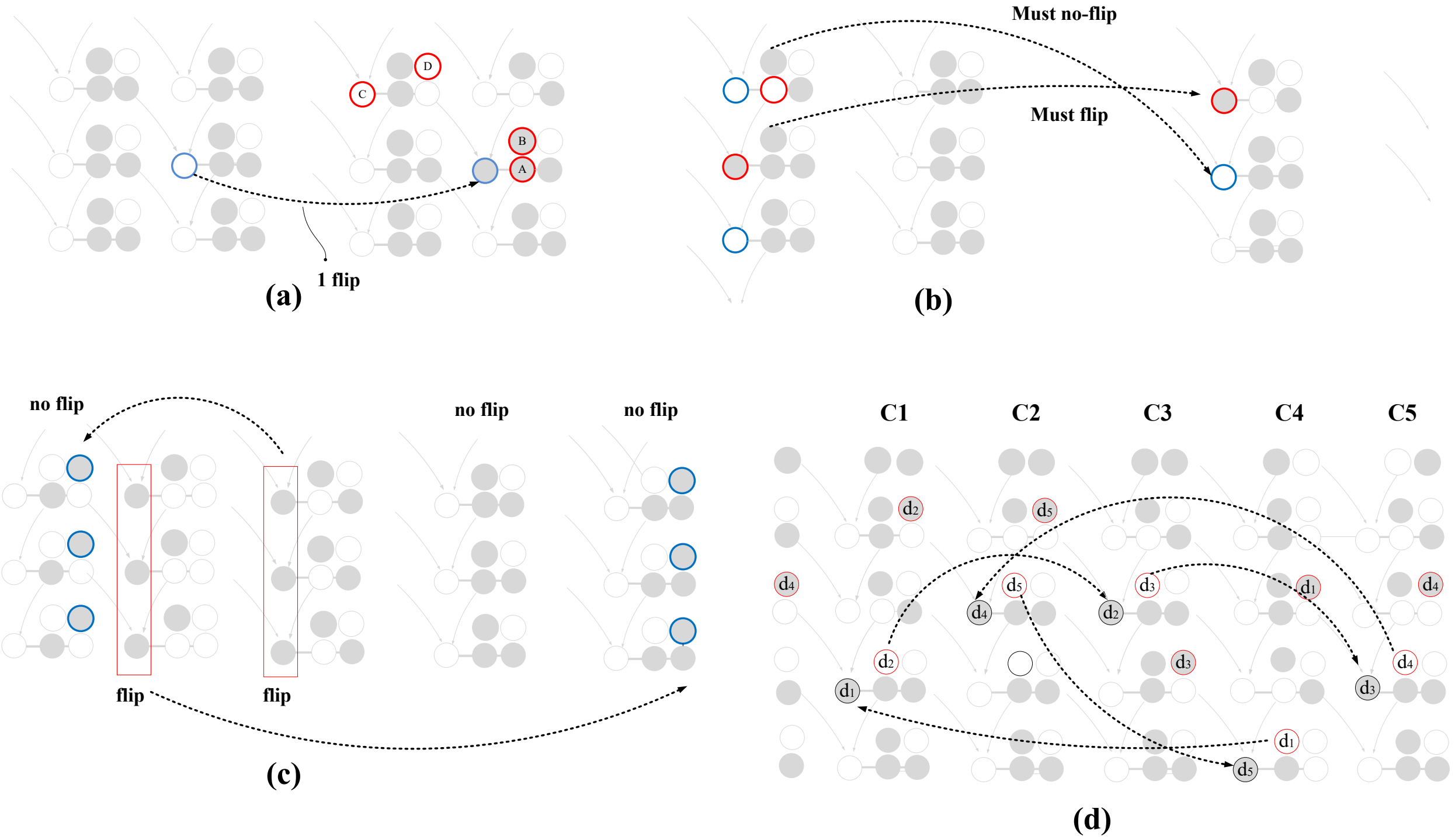

Figure SI2. Examples in which flip propagation terminates and a solution other than the planted solution is generated. (a) A dominant-literal flip propagates to an adjacent clause. (b) Flipped and unflipped dominant literals coexist in one column. (c) All dominant literals in one column are flipped and propagation extends over at least stride s. (d) Flip propagation terminates through formation of a horizontal cyclic loop.

## Theorem 1 (Exponential Suppression of Additional Equilibrium Solutions)

### Statement

$$\mathrm{n} = \ell^2$$

The following analysis uses a uniform sampling model in which each dominant literal is independently randomly flipped with probability 1/2 relative to the planted equilibrium solution. Because every flip configuration is selected with equal probability, the probability that an additional equilibrium solution is generated equals the combinatorial fraction of flip configurations that form such a solution. We further impose a propagation-independence/uniformity condition: owing to the random permutation and stride-induced connections in TBL-MSE generation, the orientations and row references at distinct propagation positions used in the proof are independently and uniformly sampled within the scope of the analysis.

Consider a Dual-TBL-MSE structure satisfying $s=\lfloor \ell/2 \rfloor - 1$ and $\gcd(s,\ell)=1$.

For an equilibrium solution other than the planted equilibrium solution and its complement to exist, a specific flip configuration is required in which flip propagation closes within the global cyclic structure.

$$\Pr[\text{extra equilibrium}] = \exp(-\Omega(\ell \log \ell))$$

Under the random-flip model and the propagation-independence/uniformity condition above, the probability that an additional equilibrium solution other than the planted equilibrium solution and its complement is generated decreases exponentially as the system size increases.

## Proof

### 1. Setup

Consider a Dual-TBL-MSE instance satisfying the following conditions:

$n=\ell^2$,

stride $s=\lfloor \ell/2 \rfloor - 1$,

planted assignment $\sigma$,

each dominant literal is independently flipped with probability $1/2$ so that the entire flip-configuration space is sampled uniformly, and the orientations and stride-induced row references required at distinct propagation positions satisfy the independence/uniformity condition in the Statement.

Let $\tau \neq \sigma, \neg\sigma$ be an additional equilibrium solution. Define the flip set as follows.

$$F = \{v : \tau(v) \neq \sigma(v)\}.$$

For an additional equilibrium to exist, $|F| \geq \ell$ is required.

### 2. Minimal Structure: Row Wrapping Cycle

A wrapping cycle in the column direction requires at least $s\ell = \Theta(\ell^2)$ flipped literals because of stride coupling and coprimality. Therefore, at the minimum scale $|F| = O(\ell)$, it is sufficient to consider row-direction cycles.

Hence, the smallest nontrivial candidate structure is a row wrapping cycle of length $\ell$.

### 3. Dual-Layer Condition (Conditional Argument)

Condition on the event that one TBL layer already contains a row wrapping cycle of length $\ell$. We calculate the probability that the same flip set also forms a wrapping cycle in the dual layer.

## 4. Probability of Forming a Row Wrapping Cycle

At each propagation step, the clause contains two literals (A,B). Under the independent random-flip model, their four joint states occur with equal probability.

For a directed row cycle to propagate, one specific orientation among the four joint states (e.g., A unchanged and B flipped) must occur. Thus, the probability that propagation is maintained at one step is 1/4.

Constructing a cycle of length $\ell$ requires $\ell-1$ successful propagation steps:

$$(1/4)^{\ell-1}.$$

For closure, the path must return to the original row index. Because there are $\ell$ possible rows, the closure probability is $1/\ell$.

The anchor position can be any of the $n$ lattice sites, while closure fixes one of the $\ell$ rows, giving a prefactor $n/\ell$.

Therefore,

$$\mathrm{P}_{\ell}^{\mathrm{cycle}} = \frac{\mathrm{n}}{\ell}\left(\frac{1}{4}\right)^{\ell-1}.$$

## 5. Additional Equilibrium Constraint

For the configuration to be an Equilibrium solution, the upper-level D-literal at each of the $\ell$ propagation steps must coincide with a previously flipped literal.

Because the row index is uniformly distributed over $\ell$ possible values,

$$\mathrm{p}_{\mathrm{D}} = \frac{1}{\ell}.$$

over all $\ell$ steps this contributes

$$(\mathrm{p}_{\mathrm{D}})^{\ell} = \left(\frac{1}{\ell}\right)^{\ell}.$$

Therefore,

$$\mathrm{P}_{\ell}^{\mathrm{eq}} = \frac{\mathrm{n}}{\ell}\left(\frac{1}{4}\right)^{\ell-1}\left(\frac{1}{\ell}\right)^{\ell}.$$

## 6. Union Bound over All $k \geq \ell$

When a solution has $|F|=k\geq\ell$, the combinatorial multiplicity of possible candidate configurations also increases with the size of the flip set. Accordingly, the union bound below sums, for each size k, both the candidate multiplicity and the probability that the corresponding configuration satisfies all propagation and equilibrium-consistency conditions. Under the propagation-independence/uniformity condition in the Statement, inclusion of the suppression contributed by the additional consistency requirements preserves, in the total sum, the exponential decay rate that appears at the minimum wrapping scale $\ell$. Therefore,

$$\mathrm{P}_{\mathrm{k}} \leq \mathrm{P}_{\ell}^{\mathrm{eq}}.$$

Applying the union bound gives

$$\Pr[\exists\, \mathrm{k} \geq \ell] \leq (\mathrm{n} - \ell + 1)\mathrm{P}_{\ell}^{\mathrm{eq}}.$$

Therefore,

$$\Pr[\text{extra equilibrium}] \leq (\mathrm{n} - \ell + 1) \cdot \frac{\mathrm{n}}{\ell}\left(\frac{1}{4}\right)^{\ell-1}\left(\frac{1}{\ell}\right)^{\ell}.$$

## 7. Asymptotic Decay

Substituting $n=\ell^2$ gives

$$(\mathrm{n} - \ell + 1)\frac{\mathrm{n}}{\ell} = \mathrm{O}(\ell^3),$$

whereas the dominant term is

$$\left(\frac{1}{4}\right)^{\ell-1}\left(\frac{1}{\ell}\right)^{\ell} = \exp\left(-\Theta(\ell \log \ell)\right).$$

A polynomial prefactor does not change the asymptotic exponential decay rate of the upper bound. Therefore,

$$\Pr[\text{extra equilibrium}] = \exp(-\Omega(\ell \log \ell)).$$

# Supplementary Note 4

## Theorem 2: Detailed Analysis of Topology-Induced Exponential Growth of the Global Search Space

### Theorem 2 (Topology-Induced Exponential Growth of the Global Search Space)

Statement.

Let $L$ denote the Topology Invariant, defined as the length of the shortest non-contractible repair cycle in the Dual-TBL-MSE structure. In TBL-MSE Violation-Repair propagation, information spanning at least the topological scale $L$ must be combined to determine global consistency. The analysis below uses the following TBL-MSE locality conditions: (i) no non-contractible conflict cycle is completed on support smaller than $L$; (ii) a partial assignment preserving local equilibrium consistency extends over every such support; and (iii) distinct repair choices cannot be eliminated by local constraints alone before global closure. Under these conditions, Resolution and Polynomial Calculus exhibit width and degree barriers, respectively, of scale $L$, while the structural candidate spaces of branching and algebraic representations grow exponentially in $L$.

$$b^{\Theta(L)}$$

Accordingly, the structural candidate search space formed by TBL-MSE grows exponentially with the Topology Invariant $L$.

Proof.

### 1. UNSAT Perturbation and Topological Locality

A Dual-TBL-MSE instance is generated to contain a planted equilibrium assignment and is therefore satisfiable. To analyze the proof complexity of Resolution and Polynomial Calculus, we consider a perturbation that preserves the local clause structure of TBL-MSE and the MSE stride connections while destroying only the global equilibrium consistency between the two TBLs.

Swapping the positions of corresponding dominant literals in the two TBLs of a Dual-TBL-MSE instance preserves the local clause structure of each node and the MSE stride connections, but breaks the planted global consistency between the two TBLs. Even after this perturbation, local Violation-Repair propagation proceeds as in the original structure, and the inconsistency introduced by the perturbation becomes visible only when repair propagation forms a global closed cycle.

Let $G_R$ denote the propagation/repair graph of this perturbation. By construction of TBL-MSE, a closed repair cycle representing global inconsistency must contain at least one non-contractible cycle, whose minimum length is the Topology Invariant L.

Lemma 1 (Local Consistency Below the Topological Scale).

Because a local restriction of size smaller than L cannot complete a non-contractible repair cycle, the global inconsistency inserted by the perturbation cannot be detected from local information alone.

Proof.

For global inconsistency to be detected, assignment information must propagate along the repair process and eventually force opposite assignments on the same variable, or equivalently form a closed conflict structure.

In TBL-MSE, however, the MSE stride connections are constructed so that such a conflict structure is not completed by a short contractible loop. Detecting global inconsistency therefore requires completion of at least one non-contractible repair cycle.

Because the minimum length of such a cycle is L, no local restriction smaller than L can complete it. Hence global inconsistency does not appear within this range, and local equilibrium consistency can be maintained. Q.E.D.

Lemma 1 provides the common starting point from which the Topology Invariant appears as a computational barrier across different proof and search mechanisms. In particular, the Resolution and Polynomial Calculus analyses below apply the local-consistency extension property of Lemma 1 to the width game and to low-degree multilinear derivations, respectively.

## 2. Resolution Width Barrier

To detect the global inconsistency generated by the perturbation, Resolution must combine dependencies among separated clauses within a single proof state.

From the Atserias-Dalmau width-game perspective, suppose the Prover can simultaneously retain fewer than L variables. By the local-consistency extension property of Lemma 1, the Adversary can maintain a partial assignment compatible with all exposed clauses as long as the currently exposed support has size less than L.

For a new constraint to conflict with an existing propagation path and force opposite assignments on the same variable, a closed conflict cycle must be formed. By Lemma 1, however, completing such a conflict requires a dependency spanning a topological scale of at least $L$.

Therefore, while the width is below $L$, a non-contractible conflict cycle representing global inconsistency cannot be completed and the Adversary can maintain the local-consistency strategy. Hence a Resolution refutation for this perturbation family cannot be completed at width below $L$. The required Resolution width therefore has

$$W_{\mathrm{res}} = \Omega(L)$$

the corresponding topological scale. In other words, the Topology Invariant $L$ specifies the minimum structural range that Resolution must combine simultaneously to detect global inconsistency.

### 3. Polynomial Calculus Degree Barrier

The same topological locality also appears in Polynomial Calculus as an algebraic degree barrier.

After Boolean multilinearization, a monomial of degree at most $d$ depends on at most $d$ variables. For $d<L$, assign to each monomial support a propagation-consistent local assignment from Lemma 1 and consider a low-degree consistency system in which overlapping supports use the same local propagation rule so that their values agree. As long as this consistency system is maintained, a derivation of degree $d<L$ combines only algebraic information from local supports smaller than the Topology Invariant.

By Lemma 1, the global inconsistency inserted by the perturbation cannot be detected on such local supports, and an assignment compatible with the local equilibrium constraints can be maintained.

Suppose a propagation-consistent assignment is extended over a local support of degree $d<L$. For this extension to fail, distinct local propagation paths would have to force opposite values on the same variable. Such a conflict, however, would imply formation of a closed conflict cycle within that support, contradicting Lemma 1.

Therefore, on local algebraic support of degree smaller than $L$, a non-contractible dependency sufficient to detect global inconsistency cannot be completed.

We express this by a linear functional $\Phi$ on the degree-$d$ multilinear polynomial space. Evaluate each monomial on the mutually consistent local propagation assignments above and extend linearly. For $d<L$, the initial clause polynomials and Boolean axioms are mapped to zero by $\Phi$, and this annihilation property is preserved under allowed Polynomial Calculus derivation steps that maintain degree at most d.

A Polynomial Calculus refutation, on the other hand, must ultimately derive the constant polynomial 1. However,

$$\Phi(1) = 1$$

Thus, a derivation of degree $d<L$ cannot derive the constant polynomial 1 and cannot complete a refutation. Therefore, for the TBL-MSE perturbation family satisfying the low-degree consistency condition above, the degree required by Polynomial Calculus has

$$\mathrm{Deg}_{\mathrm{PC}} = \Omega(\mathrm{L})$$

the corresponding topological scale. As with the Resolution width barrier, Polynomial Calculus cannot detect global inconsistency using algebraic support smaller than the Topology Invariant L. This result is not a universal lower bound for arbitrary CNFs, but a structural lower bound for the TBL-MSE perturbation family and the locality/consistency conditions defined above.

## 4. Exponential Growth in Branching Local Search

We now consider a branching local-repair search that directly follows Violation-Repair propagation.

By Lemma 1, until the search reaches the scale corresponding to the Topology Invariant L, local information alone cannot determine whether the currently selected repair path is compatible with the final global solution.

The MSE connectivity structure provides multiple local choices for repairing a violation, and these choices can remain compatible with the local equilibrium constraints until a non-contractible repair cycle is completed.

Therefore, a search using local consistency as its pruning criterion cannot eliminate these candidate branches before reaching depth corresponding to the Topology Invariant L.

Under a binary branching model in which two local repair choices remain available at each propagation step, the number of candidate repair trajectories formed up to depth L grows as

$$2^{\Theta(\mathrm{L})}$$

More generally, if the effective branching factor at each propagation step is $b>1$, the structural candidate search space has size

$$\mathrm{b}^{\Theta(\mathrm{L})}$$

Thus, the structural candidate search space of TBL-MSE grows exponentially in the Topology Invariant L.

This result directly demonstrates the role of the Topology Invariant. L is not merely a parameter describing the geometric length of a cycle; it determines the minimum propagation depth below which candidate paths cannot be distinguished using local information alone. Consequently, as L increases, the number of candidate repair trajectories that remain viable before global consistency can be checked grows exponentially.

## 5. Branch-Free Algebraic Elimination

The same topological dependency also appears when dominant-variable elimination is performed without explicit branching in GF(2), or in an equivalent multilinear algebraic representation.

Suppose that two independent topological choices exist at each propagation position across the Topology Invariant L. Each choice configuration can be represented by a binary vector of length L, so the number of possible configurations is

$$2^{\mathrm{L}}$$

If each configuration forms a distinct wrapping-loop support, the corresponding multilinear monomials also have distinct variable supports. In a multilinear polynomial representation, monomials with distinct supports are distinct basis elements and therefore remain as separate intermediate terms until eliminated by global consistency.

Accordingly, in branch-free algebraic elimination that explicitly expands wrapping-loop dependencies, the number of intermediate monomials grows as

$$\mathrm{N}_{\mathrm{mono}}(\mathrm{L}) = 2^{\Theta(\mathrm{L})}$$

More generally, if the number of effective topological choices at each propagation position is $b>1$, the same argument yields

$$\mathrm{N}_{\mathrm{mono}}(\mathrm{L}) = \mathrm{b}^{\Theta(\mathrm{L})}$$

an intermediate monomial space of the corresponding size.

Thus, removing explicit branching does not eliminate the independent topological choices spanning the Topology Invariant L. In branching search they appear as candidate repair trajectories, whereas in branch-free algebraic elimination they appear as intermediate monomials corresponding to distinct wrapping-loop supports. Both representations therefore contain structural state spaces that grow exponentially in the Topology Invariant L.

# 6. Conclusion

Resolution, Polynomial Calculus, branching local search, and branch-free algebraic elimination use different computational mechanisms, but all must process the global dependency specified by the TBL-MSE Topology Invariant.

In Resolution, this structure appears as

$$W_{\mathrm{res}} = \Omega(L)$$

a width barrier, while in Polynomial Calculus it appears as

$$\mathrm{Deg}_{\mathrm{PC}} = \Omega(L)$$

a degree barrier.

In Violation-Repair branching search, candidate branches cannot be distinguished using local information alone before reaching the Topology Invariant L; under binary branching,

$$N_{\mathrm{cand}}(L) = 2^{\Theta(L)}$$

candidate repair trajectories are formed. More generally, for an effective branching factor $b>1$,

$$N_{\mathrm{cand}}(L) = b^{\Theta(L)}$$

a structural candidate search space of the corresponding size is formed.

In branch-free algebraic elimination, when independent binary topological choices spanning the Topology Invariant L are explicitly retained as distinct wrapping-loop supports,

$$N_{\mathrm{mono}}(L) = 2^{\Theta(L)}$$

intermediate monomials are formed. For a general effective choice factor $b>1$, the number grows as

$$N_{\mathrm{mono}}(L) = b^{\Theta(L)}$$

the corresponding exponential scale.

Therefore, the Topology Invariant L, defined as the minimum non-contractible repair-cycle length, specifies the minimum structural range required to determine global consistency in TBL-MSE. In Resolution and Polynomial Calculus this appears as width and degree barriers, respectively; in branching search and branch-free algebraic elimination it appears as exponential growth in candidate repair trajectories and intermediate monomials, respectively. Hence the structural state and candidate search spaces formed by TBL-MSE grow exponentially in the Topology Invariant L. Q.E.D.

# Supplementary Note 5

## IND-CPA Security Reduction

The IND-CPA security argument for the proposed cryptosystem is based on a reduction showing that, if the two ciphertext distributions of the Literal Count Spectrum can be efficiently distinguished, this distinguishing capability can be used to recover the hidden equilibrium solution of the public-key Equilibrium-SAT instance. We first define a normally generated Spectrum and a Spectrum generated by exchanging literal counts.

### Equilibrium-Consistent Spectrum

Let $F$ be an Equilibrium-SAT instance with global equilibrium solution $\sigma$, where the solution is defined up to global complementation as $\{\sigma, \neg\sigma\}$. Let $C$ denote the clause set of $F$.

Uniformly at random select a subset $S \subseteq C$ of size $e$ and count the occurrences of each literal in $S$ to generate the Literal Count Spectrum $L(S)$.

Let $D\sigma$ denote the distribution of Spectra generated in this way.

### Swap Perturbation Family

For two literals $\ell a$ and $\ell b$, define $\text{Swap}_ab(L)$ as the Spectrum obtained by exchanging the coordinate counts of $\ell a$ and $\ell b$ in Spectrum $L$.

We distinguish two cases with respect to the hidden equilibrium solution $\sigma$.

If $\sigma(\ell a) = \sigma(\ell b)$, the two literals have the same value under $\sigma$. In this case, swapping their counts does not change the satisfaction direction of the two literals with respect to the Solution Vector. We call this an equivalent-value swap.

Conversely,

$$\sigma(\ell a) \neq \sigma(\ell b)$$

if the two literals have opposite values under $\sigma$, the count swap changes the satisfaction direction with respect to the Solution Vector. We call this an opposite-value swap.

Let $P\sigma$ denote the distribution of the perturbed Spectrum family obtained by applying an opposite-value swap to a Spectrum sampled from $D\sigma$.

The Spectrum distinguishing problem is therefore defined as deciding whether a given Spectrum was generated from the equilibrium-consistent distribution $D\sigma$ or from the perturbed distribution $P\sigma$ generated by a swap in the opposite direction with respect to the hidden solution.

## Theorem 3. IND-CPA Security Reduction under Ciphertext-Distribution and Pairwise-Distinguishability Conditions

Statement.

Let $F$ be an Equilibrium-SAT public-key instance generated by TBL-MSE, and let $\sigma$ be the hidden equilibrium solution planted in $F$.

Assume that, in the binary encryption of the proposed cryptosystem, the ciphertext distributions corresponding to two challenge messages $m0$ and $m1$ are represented, respectively, by the equilibrium-consistent Literal Count Spectrum distribution $D\sigma$ and the corresponding opposite-value swap-perturbed distribution $P\sigma$.

We further assume the following sampling conditions.

First, the reduction can sample in polynomial time, from the public key $F$, Spectra having the same distribution as the encryption algorithm.

Second, for each target variable $x_k$, the distinguisher can distinguish with at least inverse-polynomial advantage the conditional perturbation distribution induced by a pairwise swap with a reference variable $x_1$, and these swap tests can be performed on polynomially many independent samples.

Third, the advantage of the distinguisher is non-negligible in the security parameter.

Fourth, using samples from the normal distribution $D\sigma$ generated from the public key $F$, the reduction can calibrate the polarity of the distinguisher output in polynomial time.

Under these conditions, if there exists a probabilistic polynomial-time adversary $A$ that distinguishes the challenge ciphertext in the IND-CPA game with non-negligible advantage, then $A$ can be used to construct a probabilistic algorithm $B$ that recovers the hidden equilibrium solution $\sigma$ of $F$, or its global complement $\neg\sigma$, in polynomial time.

Therefore, under the computational-hardness assumption that recovering the hidden equilibrium solution of TBL-MSE-generated Equilibrium-SAT instances is infeasible in probabilistic polynomial time, the IND-CPA advantage of every PPT adversary against the proposed cryptosystem is negligible.

## Proof

### 1. Reduction from an IND-CPA Adversary to a Spectrum Distinguisher

In the IND-CPA game, adversary $A$ selects two challenge messages $m0$ and $m1$. The Challenger chooses a random bit $b \in \{0,1\}$ and

$$C^* \leftarrow Enc(F, mb)$$

generates the challenge ciphertext and provides it to $A$. After observing $C^*$, $A$ outputs a guess $b'$ for $b$.

Let the IND-CPA advantage of $A$ be

$$Adv\text{IND-CPA}(A)=|Pr[b'=b]-1/2|=\varepsilon$$

and assume that $\varepsilon$ is non-negligible.

By the ciphertext-distribution correspondence defined in the Statement, the challenge ciphertext for $m0$ has the same distribution as a Spectrum sampled from $D\sigma$, whereas the challenge ciphertext for $m1$ has the same distribution as a Spectrum sampled from $P\sigma$.

Thus, $A$ can be used to construct a Spectrum distinguisher $D$ between $D\sigma$ and $P\sigma$.

$D$ receives a Spectrum $L$ as input and passes it to $A$ in challenge-ciphertext form. If $A$ judges that it corresponds to $m0$, $D$ outputs consistent; if $A$ judges that it corresponds to $m1$, $D$ outputs perturbed.

Because the input distribution observed by $A$ is identical to the actual IND-CPA challenge distribution,

$$AdvD(D\sigma,P\sigma)=Adv\text{IND-CPA}(A)=\varepsilon$$

holds.

Therefore, if a non-negligible IND-CPA adversary exists, there exists a PPT Spectrum distinguisher $D$ that distinguishes $D\sigma$ from $P\sigma$ with non-negligible advantage.

### 2. Gauge Fixing

Because an Equilibrium-SAT solution is defined only up to global complementation, $\sigma$ and $\neg\sigma$ need not be distinguished absolutely. Choose one reference variable $x1$ and

$$\sigma(x1)=1$$

fix the gauge accordingly.

The goal is to recover the entire $\sigma$ by determining, for every $k=2,\ldots,n$, whether $x_k$ has the same or the opposite orientation as $x_1$.

### 3. Single-Bit Recovery Using the Swap Test

For each variable $x_k$, $k=2,\ldots,n$, perform the following procedure.

First, uniformly at random select a subset $S$ of size $e$ from $C$ and compute the normal Spectrum $L(S)$.

Next, exchange the counts of the literal coordinates corresponding to the reference variable $x_1$ and target variable $x_k$ to form the test Spectrum

$$L_{1\leftrightarrow k}(S)$$

as defined above.

Input this test Spectrum to distinguisher $D$ and obtain either consistent or perturbed.

If

$$\sigma(x_k)=\sigma(x_1)$$

then the two swapped literals have the same value under the hidden equilibrium solution. This is an equivalent-value swap, and the satisfaction direction with respect to the Solution Vector is preserved.

Conversely,

$$\sigma(x_k)\neq\sigma(x_1)$$

if the two literals have opposite values under the hidden solution, the swap is an opposite-value swap and the test Spectrum has the perturbed direction.

Thus, the output of $D$ can be used to determine whether $x_k$ has the same hidden orientation as the reference variable $x_1$ or the opposite orientation.

Because $\sigma(x_1)=1$ is fixed, this relative orientation information determines $\sigma(x_k)$.

### 4. Error Reduction

Because $D$ is a probabilistic distinguisher, the direction of each bit is not decided from a single output.

If $D$ has advantage $\varepsilon\geq 1/\mathrm{poly}(n)$, repeat the same swap test independently $T=\mathrm{poly}(n)$ times for each variable $x_k$ and apply majority voting.

For an appropriate polynomial $T$, a standard concentration bound reduces the error probability for each bit below $1/n^{c+1}$. A union bound then makes the probability that any of the $n$ bits is recovered incorrectly at most $1/n^c$, so the entire solution is recovered with high probability.

The total number of oracle queries is

$$O(nT)=poly(n)$$

and therefore the entire procedure runs in probabilistic polynomial time.

## 5. Full Solution Recovery and Security Consequence

Repeating this procedure for every variable $x_k$ yields

$$\sigma'=(\sigma'(x_1),\sigma'(x_2),\ldots,\sigma'(x_n))$$

the recovered assignment.

Because of gauge fixing, $\sigma'$ corresponds to the actual hidden equilibrium solution $\sigma$ or its global complement $\neg\sigma$.

Whether the recovered assignment is an actual equilibrium solution can be verified directly in polynomial time by substituting $\sigma'$ into every clause of the public Equilibrium-CNF $F$.

Therefore, if a Spectrum distinguisher $D$ exists, one can construct a probabilistic algorithm $B$ that recovers the hidden equilibrium assignment of $F$ in polynomial time.

Thus, the following polynomial-time reduction chain holds.

IND-CPA Adversary

→ Literal Count Spectrum Distinguisher

→ Relative Literal Orientation Recovery

→ Equilibrium Solution Recovery

→ Search-Equilibrium-SAT Solver

We initially assumed the existence of a PPT adversary $A$ with non-negligible IND-CPA advantage $\varepsilon$.

By the construction above, however, the existence of $A$ implies the existence of an algorithm $B$ that recovers the hidden equilibrium solution of the TBL-MSE-generated public key $F$ in probabilistic polynomial time.

This contradicts the computational-hardness assumption for Search-Equilibrium-SAT on the TBL-MSE generated family.

Therefore, provided that the ciphertext-distribution correspondence, pairwise distinguishability, and sampling conditions specified in the Statement hold, and assuming that Search-Equilibrium-SAT on the TBL-MSE generated family is hard to solve in probabilistic polynomial time, every PPT adversary A satisfies

AdvIND-CPA(A)=negl(n)

the negligible-advantage condition above.

Remark.

The direction required by this reduction is

IND-CPA Distinguishing

→ Spectrum Distinguishing

→ Search-Equilibrium-SAT

as shown above.

Thus, IND-CPA security does not require a reverse reduction from Search-Equilibrium-SAT to Spectrum Distinguishing. A reverse reduction in a Search-to-Distinguish equivalence may separately establish an additional computational relationship between the two problems, but it is not a necessary component of the IND-CPA security reduction above.

# Supplementary Note 6

## IND-CCA Extension and Ciphertext-Validity Security Analysis

In a Chosen-Plaintext Attack (CPA), an attacker may observe ciphertexts for plaintexts of its choice, whereas in a Chosen-Ciphertext Attack (CCA), the attacker may submit arbitrarily modified ciphertexts to a decryption oracle and observe the results. IND-CPA security alone therefore does not rule out attacks that repeatedly observe decryption results for modified ciphertexts to obtain additional information about the private key or plaintext.

In the proposed cryptosystem, a valid ciphertext is decrypted through a satisfiability measurement between the private Solution Vector and the Literal Count Spectrum. For a normally generated ciphertext, this measurement appears as a public reference value plus a plaintext-dependent deviation, and the decryption result itself does not directly output individual components of the Solution Vector. Nevertheless, if an attacker can repeatedly submit arbitrarily manipulated Literal Count Spectra to the decryption oracle, one must consider the possibility of gradually inferring information about the Solution Vector from changes in the measurement caused by those manipulations.

To prevent such attacks, the proposed construction adds a ciphertext-validity mechanism that verifies the ciphertext before returning the decryption result. The basic method is to encode, within the same ciphertext structure, the plaintext $m$ together with a verification value $H(m)$ computed from $m$. Here $H$ is a cryptographic hash function, and the sender converts $m$ and $H(m)$ separately into Literal Count Spectra of the proposed cryptosystem and transmits them together.

Writing encryption as Enc, a valid ciphertext can be represented conceptually as follows.

$$C = (\text{EncPK}(m), \text{EncPK}(H(m)))$$

The receiver decrypts both components with the private key to obtain a plaintext candidate $m'$ and a verification value $h'$.

$$(m', h') = \text{DecSK}(C)$$

The receiver then checks the following ciphertext-validity condition.

$$h' = H(m')$$

Only when this condition holds is $m'$ returned as the valid decryption result; otherwise, the ciphertext is classified as invalid and rejected without returning a decryption result.

If an attacker arbitrarily modifies the Literal Count Spectrum of a ciphertext, at least one of the decrypted message or verification value will generally change. For the modified ciphertext to be accepted by the decryption oracle as valid, the two decrypted values must still satisfy $h'=H(m')$. Thus, an attack that merely changes selected Spectrum counts and observes the resulting decryption must simultaneously satisfy the consistency condition between the message and verification value.

In particular, even if the attacker modifies the message component so that $m$ changes to $m'$, the ciphertext-validity test fails unless the verification component is simultaneously manipulated to decrypt to $H(m')$. Conversely, modifying only the verification component also causes rejection if it does not match the decrypted message. The combined message-verification structure therefore imposes an additional consistency requirement on transforming an arbitrary Spectrum perturbation into a valid ciphertext.

A crucial point in this verification process is that no internal satisfiability measurement or partial decryption result is exposed for an invalid ciphertext. The decryption algorithm first decrypts the entire ciphertext internally to obtain $m'$ and $h'$, then checks the validity condition, and returns only the same failure symbol $\perp$ if verification fails. Consequently, the attacker cannot directly observe from the decryption-oracle output how individual Spectrum changes in an invalid ciphertext relate to the Solution Vector.

Formally, after first computing $(m',h')=Dec_{SK}(C)$, define the verification-enabled decryption algorithm $Dec^*_{SK}$ as follows.

$$Dec^*_{SK}(C) = m', \text{ if } h' = H(m')$$

$$Dec^*_{SK}(C) = \perp, \text{ otherwise}$$

The purpose of this ciphertext-validity structure is not to change the underlying IND-CPA encryption structure itself, but to restrict the output of the decryption oracle on ciphertexts arbitrarily generated or modified by an attacker. Valid ciphertexts are decrypted deterministically as before, whereas ciphertexts that fail the message-verification consistency relation are removed before plaintext or internal satisfiability information is output.

For this validity mechanism to contribute to IND-CCA security, three conditions are required together. First, $H$ must provide an unpredictable verification value in the Random Oracle Model, or an equivalently strong cryptographic property. Second, for malformed ciphertexts, the implementation must not distinguishably expose internal satisfiability measures, partial decryption results, or failure causes; every failure must be returned as the same symbol $\perp$. Third, the implementation must not leak pre-validation internal information through side channels such as timing, memory access, or error-handling differences. Under these conditions, a decryption query based on Spectrum perturbation returns no plaintext information unless it simultaneously satisfies a valid message-tag relation, so the adaptive decryption channel unavailable under IND-CPA is blocked by the validity gate.

Accordingly, this paper uses the Message-Tag Consistency Check as a ciphertext-validity layer for the IND-CCA extension of the proposed cryptosystem. Under the Random Oracle Assumption, uniform rejection, side-channel-free implementation, and the condition that the ability to generate a new valid ciphertext independent of the challenge does not bypass the underlying IND-CPA hardness, accept/reject outcomes for malformed Spectra should not provide the attacker with non-negligible information about the Solution Vector or challenge plaintext. This analysis provides a computational basis for blocking adaptive chosen-ciphertext attacks in the proposed structure. A complete reduction theorem for the full standard IND-CCA game would, however, require additional formalization including valid-ciphertext forgery probability and adaptive query simulation; the claim of this Note is therefore limited to the IND-CCA security argument and the validity mechanism under the stated conditions.

# Supplementary Note 7

## Security-Strength Estimation and Parameter Selection

This Note quantifies the combinatorial search scale required to recover a global equilibrium solution in Topology-Induced Equilibrium-SAT-based cryptography and uses it to estimate cryptographic parameter sizes. The central observation is that, among the equilibrium states possible in one local clause, a state consistent with the global equilibrium solution must be selected, and these local equilibrium selections must succeed consistently across the entire literal space before the global equilibrium solution can be recovered.

The security scale calculated in this analysis is not the actual running time of a specific solver or a concrete-security lower bound against all possible attacks. It is a security-estimation model that treats the minimum local equilibrium selections required to cover the entire literal space as independent combinatorial choices, estimates the combinatorial scale of global equilibrium recovery, and compares different E-kSAT parameters. Additional clause repetition and topological coupling occurring in actual TBL-MSE instances are not counted as independent security contributions.

### 1. Local Equilibrium State Space

An E-kSAT clause contains k Boolean literals, so the number of possible local Boolean states is

$$2^{k}$$

as given above.

Under the Equilibrium condition, the numbers of TRUE and FALSE literals in a clause must be as balanced as possible. Thus, when k is even, exactly k/2 literals must be TRUE; when k is odd, either (k−1)/2 or (k+1)/2 literals must be TRUE.

Accordingly, if N_eq(k) denotes the number of equilibrium states possible in one E-kSAT clause, then

$$N_{eq}(k) = \{\ C(k, k/2),\ \ k \text{ even};\ \ \ 2C(k, (k-1)/2),\ \ k \text{ odd}\ \}$$

it can be written as follows.

For example, in E-3SAT, among the total

$$2^{3} = 8$$

local Boolean states,

$$N_{eq}(3) = C(3,1) + C(3,2) = 3 + 3 = 6$$

satisfy the Equilibrium condition. That is, each of the two equilibrium patterns, 2T1F and 1T2F, contains three states.

In E-5SAT, among the total

$$2^5 = 32$$

local Boolean states,

$$\mathrm{N_{eq}}(5) = \mathrm{C}(5,2) + \mathrm{C}(5,3) = 10 + 10 = 20$$

satisfy the Equilibrium condition. Thus, each of the two equilibrium patterns, 2T3F and 3T2F, contains ten states.

The Equilibrium condition therefore permits only those states among all $2^k$ local Boolean states in which TRUE and FALSE are balanced.

## 2. Global Equilibrium Selection Probability

In an instance generated by Dual-TBL-MSE, the planted equilibrium solution $\sigma$ and its global complement $\neg\sigma$ form a complementary global equilibrium solution pair.

Among the $N_{eq}(k)$ equilibrium states possible in one local clause, two local states are consistent with this global complementary solution pair. We therefore define the combinatorial probability that one local equilibrium selection agrees with the global equilibrium pair as

$$\mathrm{p_{eq}(k)} = \frac{2}{\mathrm{N_{eq}(k)}}$$

the expression above.

Accordingly, for E-3SAT and E-4SAT,

$$\mathrm{p_{eq}}(3) = \mathrm{p_{eq}}(4) = \frac{2}{6} = \frac{1}{3}$$

while for E-5SAT and E-6SAT,

$$\mathrm{p_{eq}}(5) = \mathrm{p_{eq}}(6) = \frac{2}{20} = \frac{1}{10}$$

as shown above.

Here $p_{eq}$ must be distinguished from $N_{eq}(k)/2^k$, the probability that an arbitrary local Boolean assignment satisfies the Equilibrium condition. For example, in E-5SAT, $20/32=5/8$ is the fraction of arbitrary local Boolean states satisfying the Equilibrium condition. By contrast, $2/20=1/10$, used in the present security analysis, is the combinatorial fraction corresponding to selecting one of the two states consistent with the planted global complementary equilibrium pair from among the 20 local states satisfying the Equilibrium condition.

Accordingly, for the analysis of global equilibrium solution recovery in this Note, we use

$$p_{\mathrm{eq}}(k) = \frac{2}{N_{\mathrm{eq}}(k)}$$

this latter quantity.

## 3. Minimum Number of Local Selections Required for Global Equilibrium Consistency

For $n$ Boolean variables, each variable has a literal and its complement, giving a total of $2n$ signed literal positions. To recover the global equilibrium solution, the TRUE/FALSE states corresponding to these $2n$ literal positions must be determined consistently across the entire system with respect to a single global equilibrium direction.

One local equilibrium selection for an E-kSAT clause determines the states of $k$ literal positions at once. Therefore, in the ideal case with no literal overlap, the minimum number of local clause-level equilibrium selections required to determine the states of all $2n$ literal positions at least once is

$$R_{\min}(k, n) = \lceil \frac{2n}{k} \rceil$$

as given above.

For continuous comparison of security scales in the present parameter estimation, we use the approximation

$$R_{\min}(k, n) \simeq \frac{2n}{k}$$

shown above.

Thus, $2n/k$ is not the total number of clauses in the actual public key. It is a continuous approximation to the minimum number of local equilibrium selections required to determine, at the clause level, the states of all $2n$ signed literal positions at least once and connect them consistently into one global equilibrium direction.

In an actual TBL-MSE instance, the same literal appears repeatedly in multiple clauses, so the number of clauses whose constraints must be satisfied exceeds this minimum coverage. However, clauses sharing the same literal are not independent constraints; counting all of them as additional independent selections could overestimate the combinatorial security scale.

Accordingly, this analysis does not add repeated clause occurrences as independent security contributions and uses only the minimum local-selection count $2n/k$ required to determine the states of all $2n$ signed literal positions once. This is a minimum-coverage-based combinatorial estimation that avoids double-counting the additional constraints and coupling arising in the actual TBL-MSE topology as separate independent security quantities.

For example, in E-5SAT, one local equilibrium selection must choose one of the two states consistent with the global equilibrium pair from among 20 equilibrium states. For the entire n-variable system, the model requires at least approximately $2n/5$ local equilibrium selections to be consistent with the global equilibrium.

## 4. Combinatorial Security Strength of Equilibrium Solution Recovery

The probability that one local equilibrium selection agrees with the global equilibrium pair is

$$p_{eq}(k) = \frac{2}{N_{eq}(k)}$$

Let the minimum local-selection count covering the entire literal space be $R_{min}(k,n) \simeq 2n/k$. Treating these minimum selections as independent combinatorial choices, the probability of selecting a configuration consistent with the global equilibrium solution is

$$P_{eq}(k,n) = \left(\frac{2}{N_{eq}(k)}\right)^{2n/k}$$

as given above.

Defining the corresponding combinatorial security scale as $S_{eq} = -\log_2 P_{eq}$ gives

$$S_{eq}(k,n) = \frac{2n}{k} \log_2\left(\frac{N_{eq}(k)}{2}\right)$$

the expression above.

Therefore, if the target combinatorial security scale is set to S bits, the required number of variables is estimated as

$$n_{eq} = \frac{kS}{2 \log_2\left(\frac{N_{eq}(k)}{2}\right)}$$

shown above.

This calculation is a parameter-estimation model that treats the minimum local selections required to cover the entire literal space as independent combinatorial choices. Because local constraints in an actual TBL-MSE instance are coupled through cyclic topology, this does not mean that TBL-MSE physically decomposes into $2n/k$ independent subinstances.

Rather, actual instances contain clause repetition and topological coupling beyond this minimum coverage. By not counting this additional structure as independent security contributions and using only the minimum local-selection count, the analysis conservatively estimates the combinatorial scale of global equilibrium recovery.

## 5. Security Scale of E-5SAT

For E-5SAT, N_eq(5)=20, so the probability that one local equilibrium selection agrees with the global equilibrium pair is

$$p_{eq}(5) = \frac{2}{20} = \frac{1}{10}$$

as shown above. In the continuous approximation, the minimum local-selection count for the entire n-variable system is

$$R_{min}(5, n) \simeq \frac{2n}{5}$$

and therefore

$$P_{eq}(5, n) = \left(\frac{1}{10}\right)^{2n/5}$$

with the corresponding security scale

$$S_{eq}(5, n) = \frac{2n}{5} \log_2 10$$

For a 256-bit combinatorial security scale,

$$256 = \frac{2n}{5} \log_2 10$$

and hence

$$n = \frac{5 \times 256}{2 \log_2 10} \approx 192.66$$

Therefore, for an integer number of variables,

$$n_{eq} = 193$$

is obtained.

Similarly, the 512-bit and 1024-bit combinatorial security scales require approximately $n_eq≈386$ and $n_eq≈771$ variables, respectively.

For exact integer coverage, $R_min=\lceil 2n/k \rceil$ may be used; for continuous comparison across parameters and calculation of variable counts, we use the $2n/k$ approximation.

## 6. Comparison with Relaxed SAT Solution Search

If the Equilibrium condition is removed and only the conventional SAT condition is considered, the only disallowed local Boolean state of a k-literal clause is the state in which all literals are FALSE.

Therefore, the number of local states satisfying the conventional SAT condition is

$$N_{relax}(k) = 2^k - 1$$

and the probability that an arbitrary local Boolean state satisfies the conventional SAT condition is

$$p_{relax}(k) = \frac{2^k - 1}{2^k}$$

as given above.

For example, in conventional 3-SAT, seven of the eight local Boolean states satisfy the conventional SAT condition, so $p_relax(3)=7/8$. In conventional 5-SAT, 31 of the 32 local Boolean states are allowed, so $p_relax(5)=31/32$.

Applying, as a comparison benchmark, the same minimum local-selection count that covers the entire literal space as in Equilibrium solution recovery gives

$$P_{relax}(k, n) = \left(\frac{2^k - 1}{2^k}\right)^{2n/k}$$

and

$$S_{relax}(k, n) = \frac{2n}{k} \log_2\left(\frac{2^k}{2^k - 1}\right)$$

respectively.

Therefore, the number of variables corresponding to a target combinatorial scale S is

$$n_{relax} = \frac{kS}{2 \log_2\left(\frac{2^k}{2^k - 1}\right)}$$

as expressed above.

For example, because p_relax(3)=7/8 in conventional 3-SAT, the 256-bit combinatorial scale gives

$$n_{\text{relax}} = \frac{3 \times 256}{2 \log_2(8/7)} \approx 1994$$

whereas E-3SAT has p_eq(3)=1/3 and therefore n_eq≈243 at the same 256-bit combinatorial scale.

The difference is even larger for E-5SAT. Equilibrium solution recovery has p_eq(5)=1/10, whereas the relaxed condition of conventional SAT has p_relax(5)=31/32. Consequently, the variable counts corresponding to the 256-bit combinatorial scale differ substantially: n_eq≈193 and n_relax≈13,973, respectively.

This difference arises from the fundamentally different local-state structures permitted by conventional SAT and Equilibrium-SAT. Conventional SAT permits many local Boolean states that satisfy a clause, whereas Equilibrium-SAT requires a balanced equilibrium condition; for global solution recovery, one must further select, among those equilibrium states, the global complementary direction consistent with the entire topology.

## 7. Parameter Estimates

Applying the analysis above to E-3SAT, E-4SAT, E-5SAT, and E-6SAT yields the following parameter scales.

| E-kSAT | N_eq(k) | p_eq | n_eq 256 | n_eq 512 | n_eq 1024 | n_relax 256 | n_relax 512 | n_relax 1024 |
| --- | --- | --- | --- | --- | --- | --- | --- | --- |
| E-3SAT | 6 | 1/3 | 243 | 485 | 970 | 1,994 | 3,987 | 7,974 |
| E-4SAT | 6 | 1/3 | 324 | 647 | 1,293 | 5,499 | 10,998 | 21,996 |
| E-5SAT | 20 | 1/10 | 193 | 386 | 771 | 13,973 | 27,946 | 55,891 |
| E-6SAT | 20 | 1/10 | 232 | 463 | 925 | 33,803 | 67,606 | 135,211 |

Table SI7. Combinatorial parameter estimates for Equilibrium solution recovery and relaxed SAT solution search. n_eq is the variable scale obtained from the security-estimation model in which the minimum local-selection count 2n/k required to cover all 2n literal positions is used and every local equilibrium selection must agree with the global complementary equilibrium pair. n_relax is a comparison benchmark obtained by applying the same minimum-coverage counting framework to the local

satisfiability condition of conventional k-SAT. These values are not concrete-security lower bounds for any specific solver or structural attack.

In the Equilibrium solution-recovery model, E-5SAT requires the smallest number of variables for the same target combinatorial security scale. In particular, $n_eq \approx 193$ and $n_eq \approx 386$ at the 256-bit and 512-bit scales, respectively, so the larger power-of-two values $n=256$ and $n=512$ can be selected as representative parameter sets.

For an n-bit private Solution Vector, the corresponding private-key sizes are 32 bytes and 64 bytes, respectively.

## 8. Ciphertext Count Representation and q

q denotes the number of bits used to represent each literal count in a Literal Count Spectrum. Because one Spectrum contains a count for each variable $x_i$ and its complement $\neg x_i$, it consists of $2n$ counts in total.

If each count is represented using q bits, the size of one Spectrum is

$$2nq \text{ bits}$$

and in bytes it is

$$\frac{2nq}{8} \text{ bytes}$$

as given above.

In particular, for $q=4$, one literal count is represented by a 4-bit nibble and can store

$$0 \leq c_i \leq 15$$

the corresponding range of values. The size of one Spectrum is therefore

$$\frac{2n \times 4}{8} = n \text{ bytes}$$

as shown above.

Even if a literal appears 16 or more times in the public key, this does not directly prevent the use of $q=4$. q represents the literal count in an individual Spectrum generated from the clause subset selected during encryption, not the literal multiplicity in the entire public key.

Accordingly, if any literal count in the selected clause subset reaches

$$c_i \geq 2^q$$

the subset can be rejected and a new subset sampled. For $q=4$,

$$c_i < 16$$

is the ciphertext-representation condition.

## 9. Security Interpretation

The combinatorial analysis in this Note interprets the security structure of Topology-Induced Equilibrium-SAT in two stages: Local Equilibrium Selection and Global Topological Consistency.

In the first stage, one E-kSAT local clause has $N_{eq}(k)$ equilibrium states, but only two states agree with the global complementary equilibrium pair. Thus, the combinatorial ambiguity of one local selection is $N_{eq}(k)/2$, corresponding to a combinatorial information scale of $\log_2(N_{eq}(k)/2)$.

In the second stage, at least approximately $2n/k$ local equilibrium selections are required to determine the states of all $2n$ signed literal positions at the clause level, and all of these selections must be consistent with the same global equilibrium direction to reach the global equilibrium solution.

Actual TBL-MSE instances contain more clause constraints than this minimum coverage because of literal repetition and cyclic coupling. This analysis, however, does not count all such additional constraints as independent security factors. The security scale is therefore calculated from the minimum local-selection count required to cover the entire literal space once, rather than by directly using the actual clause count as the exponent.

In summary, the combinatorial security model of this study can be expressed as follows.

$$\begin{aligned}&\text{Minimum Local Coverage} \rightarrow \text{Local Equilibrium Selection} \rightarrow \text{Global Topological Consistency} \\ &\qquad \rightarrow \text{Global Equilibrium Recovery}\end{aligned}$$

The comparison with relaxed SAT quantitatively illustrates this structural difference. In conventional SAT, a k-literal clause permits $2^k-1$ local Boolean states, and as $k$ increases the allowed fraction rapidly approaches $1-1/2^k$. In Equilibrium-SAT, by contrast, only balanced local states are permitted; global solution recovery further requires selecting, among them, a direction consistent with the global complementary equilibrium pair across the entire topology.

Moreover, this estimate does not count the clause constraints and topological coupling repeatedly appearing in actual TBL-MSE as additional independent security quantities; it uses only the minimum local-selection count required to determine the states of all $2n$ signed literal positions once.

Consequently, even when only the minimum-coverage count is used, without adding the additional clause repetition and topological coupling of actual TBL-MSE as independent security quantities, a large quantitative difference appears between relaxed SAT and Equilibrium-SAT. This clearly shows that the central computational barrier to solving Topology-Induced Equilibrium-SAT lies not simply in increasing the number of clauses or in local satisfiability, but in the structure of recovering global equilibrium consistency across the entire topology from a restricted set of local equilibrium states.

# Supplementary Note 8

## Analysis of Homomorphic-Encryption Extensibility

In the proposed cryptosystem, a ciphertext is represented as a Literal Count Spectrum generated from a subset of the clauses constituting the public key. The Literal Count Spectrum is a coefficient vector recording the occurrence count of each literal in the selected clauses, and decryption computes the inner-product value between the private Solution Vector and the Literal Count Spectrum. This structure provides a basis for performing homomorphic operations between Spectra without decrypting the ciphertexts.

An important feature of the proposed structure is that a Literal Count Spectrum is not an arbitrary coefficient vector, but is generated from a CNF satisfying the Equilibrium condition. A valid Spectrum therefore has a structure constrained by the TRUE/FALSE distribution within each clause and by literal-complement relations. These Equilibrium constraints provide linearity of the inner-product value for addition and can serve as structural conditions that restrict the degrees of freedom of cross terms generated under multiplication.

### 1 Additive Homomorphic Structure

Let the Literal Count Spectra corresponding to two ciphertexts be $LS_1$ and $LS_2$, and let the Solution Vector be $V$. The inner-product value $M$ for a Spectrum $LS$ is a linear function determined by the coefficient of each literal and $V$.

Therefore, for the sum of two Spectra,

$$M(LS_1 + LS_2) = M(LS_1) + M(LS_2)$$

holds.

Thus, if the coefficients of two Literal Count Spectra are added componentwise without decrypting the ciphertexts, the inner-product value obtained at decryption is likewise the sum of the individual inner-product values. This property follows directly from the linearity of the Literal Count Spectrum and the inner-product computation, rather than from a separate evaluation key or noise-management procedure.

The Equilibrium condition provides a reference value here. For example, if every selected clause is constructed to contain a fixed number of TRUE literals, the inner-product value of a valid Spectrum has a reference value determined by the number of selected clauses. The plaintext is represented by a prescribed deviation from this reference value, so after adding two Spectra the reference value and deviation can still be interpreted separately.

Therefore, as long as appropriate plaintext encoding and closure conditions for valid Spectra are maintained, addition of Literal Count Spectra can be mapped to an addition operation in the plaintext domain.

## 2 Multiplicative Extension and the Role of the Equilibrium Constraint

Multiplication introduces a different issue from addition. Multiplying the linear representations of two Spectra generates cross terms among their coefficients, and repeated multiplication can rapidly increase the number of high-degree monomials.

In the proposed structure, however, these monomials are not generated from completely independent Boolean variables. Every clause generated by TBL-MSE must satisfy the Equilibrium condition, and each variable's literal and complementary literal are themselves complementary.

For a Boolean variable $x$, if $x$ is TRUE its complement is FALSE, and vice versa. Thus, within the valid assignment domain, terms involving the same variable or complementary literals do not represent independent states.

For example, in a Boolean representation, repeated multiplication of the same variable does not create a new degree of freedom, so

$$x^2 = x$$

can be reduced accordingly; and because a variable and its complement cannot both be TRUE,

$$x(1-x) = 0$$

holds.

These relations also hold for general Boolean constraints, but Equilibrium-SAT adds clause-level constraints. In E-3SAT, a state in which all three literals of a clause are TRUE or all are FALSE is disallowed, and every valid clause contains either one or two TRUE literals.

Let the three literal values of a clause be $a,b,c \in \{0,1\}$. In a valid Equilibrium state,

$$(a,b,c) \neq (0,0,0)$$

and

$(a,b,c) \neq (1,1,1)$

must hold.

Therefore, among the terms generated during multiplication, a term corresponding only to such a forbidden state makes no contribution on the valid Equilibrium domain. Moreover, if distinct monomials take identical values on every valid Equilibrium assignment, they need not be maintained as independent terms and can instead be represented in the same equivalence class.

Thus, the role of the Equilibrium condition is not to delete monomials arbitrarily after multiplication, but to restrict the full Boolean state space to the valid state space satisfying Equilibrium and thereby identify expressions that are equivalent or identically zero on that restricted space.

Conceptually, this process can be represented as follows.

Multiplication
→ generation of cross terms

→ application of Boolean relations

→ restriction to the valid Equilibrium state space

→ identification of zero or equivalent terms

→ reduced polynomial representation

Accordingly, pruning should be defined not as an approximation, but as an algebraic reduction applied only to terms that preserve the same decryption result on valid Equilibrium assignments.

## 3 Equilibrium-Constrained Polynomial Reduction

To formalize the multiplicative extension, the Equilibrium condition can be expressed as polynomial constraints.

Let $a,b,c$ be the literal values in clause $C_j$. In E-3SAT, states in which all literals are simultaneously TRUE or simultaneously FALSE are excluded. Therefore, on the valid state space,

$$abc = 0$$

and

$$(1-a)(1-b)(1-c) = 0$$

hold.

Expanding the second expression gives

$$1 - a - b - c + ab + ac + bc - abc = 0$$

and applying $abc=0$ gives

$$ab + ac + bc = a + b + c - 1$$

This relation provides a simple example of how the Equilibrium condition can be used in multiplication. Rather than retaining all three pairwise quadratic terms as independent monomials, their sum can be converted to a lower-degree expression on the valid Equilibrium state space.

Importantly, this does not mean that $ab$, $ac$, and $bc$ can be individually removed arbitrarily. The Equilibrium condition provides an algebraic dependency among them, and the reduction must preserve these identities.

More generally, let $P$ denote the polynomial resulting from multiplication and $I_{EQ}$ the set of constraints generated by the Equilibrium condition. One can reduce the post-multiplication polynomial to a simpler equivalent expression on the valid state space defined by $I_{EQ}$.

That is, choose a reduced polynomial $P'$ such that the original polynomial $P$ and $P'$ satisfy, for every valid Equilibrium assignment,

$$P = P'$$

From this perspective, the Equilibrium condition is not merely a criterion for deciding decryption validity; it can also serve as an algebraic constraint that limits the degrees of freedom of polynomial representations generated by multiplication.

## 4 Scope of the Homomorphic Extension

Because of the linearity of the Literal Count Spectrum, an additive operation is naturally inherent in the proposed cryptosystem. A multiplicative operation, by contrast, generates cross terms and high-degree monomials and therefore additionally requires polynomial reduction using the Equilibrium constraints.

In particular, the E-3SAT Equilibrium condition restricts the allowed Boolean state space and thereby induces algebraic dependencies among some high-degree or cross terms. Reducing the polynomial generated after multiplication with respect to these constraints provides a possible route for suppressing growth in representation size.

This structure, however, does not immediately provide Fully Homomorphic Encryption of arbitrary depth. Establishing complete multiplicative homomorphism requires further analysis of closure conditions ensuring that the ciphertext remains a valid Spectrum representation after each multiplication, a concrete polynomial-reduction algorithm, the growth rate of representation size with multiplicative depth, decryption correctness, and the security of evaluated ciphertexts.

Accordingly, this study presents the additive homomorphic structure based on the linearity of the Literal Count Spectrum as the basic homomorphic property, and presents polynomial reduction using algebraic dependencies generated by the Equilibrium constraints as a structural basis for a limited multiplicative homomorphic extension.